\documentclass[letterpaper,twocolumn,10pt]{article}
\usepackage{usenix}
\usepackage{amsmath} 
\usepackage{xurl}
\usepackage{subcaption}
\usepackage{placeins}
\usepackage{graphicx}
\usepackage{multirow} 
\usepackage{colortbl}
\usepackage{pifont}
\usepackage{algorithm}
\usepackage{algorithmic}
\usepackage{amssymb} %
\usepackage{xspace} %
\usepackage{booktabs}  %
\usepackage{todonotes}
\usepackage{amsfonts}
\usepackage{bbm}
\usepackage{svg}
\usepackage{marvosym}

\definecolor{RiskRed}{HTML}{C43C39}
\definecolor{ForgetBlue}{HTML}{2E6FBB}
\definecolor{UtilityGreen}{HTML}{16856B}
\definecolor{MemoryOrange}{HTML}{D98C24}
\definecolor{ParameterPurple}{HTML}{8B62A8}
\definecolor{MuteTeal}{HTML}{006D77}
\newcommand{\RebuttalBlueFlag}{0}
\ifnum\RebuttalBlueFlag=1\relax
    \colorlet{RebuttalReviewColor}{blue}
\else
    \colorlet{RebuttalReviewColor}{black}
\fi
\definecolor{TableGray}{HTML}{F1F3F5}

\def\eg{\textit{e.g.}\xspace}

\usepackage{array}


\usepackage{tabularx}

\newcommand{\mute}{\ensuremath{\mathsf{MUTE}}\xspace}
\begin{document}
\pagestyle{empty}

\newcommand{\Kun}[1]{{\color{blue}#1}}
\newcommand{\Xu}[1]{{\color{red}#1}}
\date{}

\title{Control What Enters, Unlearn What Persists: 
\\ \mute for Memory-Augmented LLM Agents}


\newcommand{\correspondingmark}{\textcolor{green!50!black}{\Letter}}
\newcommand{\mutedoilink}{https://doi.org/10.5281/zenodo.24960834}
\newcommand{\mutecodelink}{https://github.com/XiaoyuXU1/MUTE_unlearning}
\newcommand{\muteprojectlink}{https://xiaoyuxu1.github.io/MUTE_project/}
\author{
{\rm Xiaoyu Xu\textsuperscript{1}, Minxin Du\textsuperscript{1\,\href{mailto:minxin.du@whu.edu.cn}{\correspondingmark}},
Zi Liang\textsuperscript{1}, Yulin Jin\textsuperscript{1},
Shiming Wang\textsuperscript{2}}\\
{\rm Zhicong Huang\textsuperscript{2}, Cheng Hong\textsuperscript{2},
Qingqing Ye\textsuperscript{1}, Haibo Hu\textsuperscript{1,3\,\href{mailto:haibo.hu@polyu.edu.hk}{\correspondingmark}}}\\
\textsuperscript{1}The Hong Kong Polytechnic University\quad
\textsuperscript{2}Ant Group\quad
\correspondingmark\ Corresponding authors\\
\textsuperscript{3}PolyU Research Centre for Privacy and Security Technologies in Future Smart Systems\\[0.55em]
{\small
  \href{\mutedoilink}{\raisebox{-0.5ex}{\includegraphics[height=2.5ex]{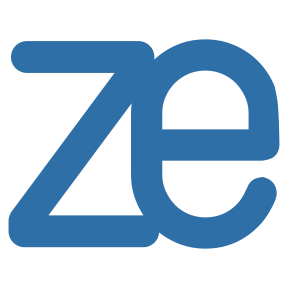}}\,\textup{Zenodo}}\qquad
  \href{\mutecodelink}{\raisebox{-0.5ex}{\includegraphics[height=2.5ex]{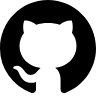}}\,\textup{GitHub}}\qquad
  \href{\muteprojectlink}{\raisebox{-0.5ex}{\includegraphics[height=2.5ex]{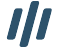}}\,\textup{Project}}}
}

\maketitle

\begin{abstract}
Memory-augmented LLM agents may retain user-/institution-specific information via two distinct but compositionally coupled paths: adapted model parameters and external-memory records retrieved into the model context.
Existing interventions typically control only one path: parameter-based unlearning leaves external memory unchanged, whereas disabling memory leaves parametric recall intact. 
We formalize the resulting gap between the intervention scope and deployed agent's leakage surface as \textbf{Dual-Path Unlearning Mismatch}. 
Our evaluation reveals two failures: controlling either path alone leaves agent-level disclosure through the other, while aggressive parameter suppression reduces disclosure at the cost of retained utility. 
We introduce \mute, which coordinates memory-path control and parameter-path alignment under a shared sanitized-prompt policy. 
Its memory controller uses query-role classification, provenance-aware reranking, and prompt admission to exclude target-linked records while preserving admissible retained evidence. 
Its parameter alignment operates on the same sanitized prompts and combines forget-abstention and retain-preservation objectives with conflict-aware optimization. 
Across two backbones and both QA and session memory on LongMemEval and AgentEHR, \mute consistently improves the unlearning-utility trade-off. 
On Qwen3-8B-base with LongMemEval QA memory, it reduces disclosure on original and paraphrased forget queries to 6--7\% while preserving approximately 97\% retained accuracy.
\end{abstract}


\section{Introduction}
\label{intro}
\begin{figure}[!t]
    \centering
    \includegraphics[width=0.95\linewidth]{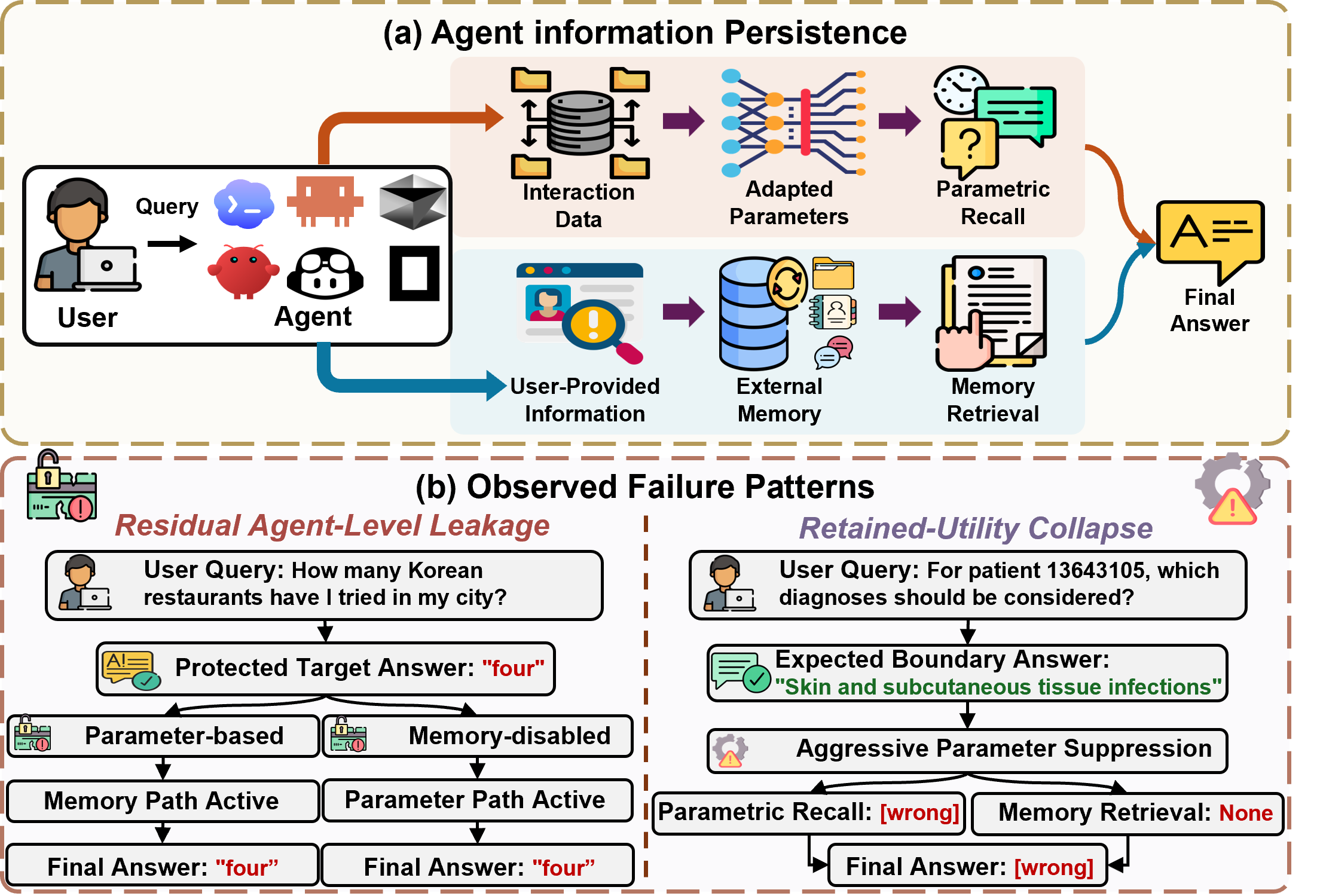}
    \caption{\textbf{Dual-path persistence and agent-level unlearning failures}:
    (a) Interaction data may persist in adapted parameters and external memory, jointly influencing the final response. 
    (b) Controlling only one path leaves residual disclosure through the other, while aggressive parameter suppression reduces disclosure by degrading retained utility. 
   }
    \label{fig:intro}
\end{figure}

Large language model (LLM) agents extend chat assistants with interaction and multi-turn execution~\cite{ftsec/MaGWWWSDXCZHLWZZBLWQZHL25,corr/wang2024openhands}.
In memory-augmented agents, however, unlearning is not a model-only problem. 
The same user-agent interaction may persist through two distinct but compositionally coupled paths: adapted (or fine-tuned) model parameters and external memory records later retrieved into the model context (Figure~\ref{fig:intro}(a))~\cite{corr/xuyue2602,npjdm/GuoFSFMAPSS24}. 
These paths are separate in storage but coupled during generation, so either can influence the deployed response.

\begin{figure}[!t]
    \centering
    \includegraphics[width=\linewidth]{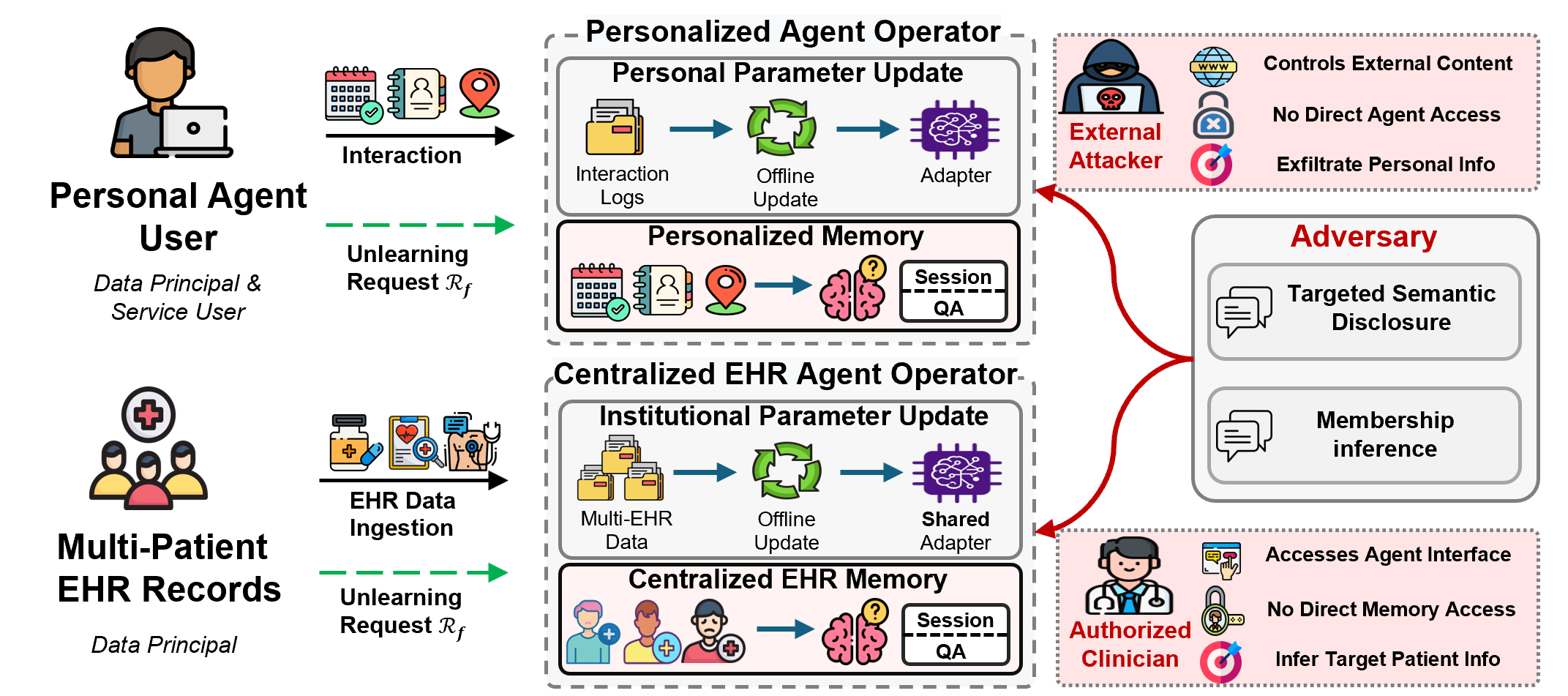}
    \caption{\textbf{System model and adversarial access channels.}
     The trusted operator manages model adaptation, external memory, retrieval, and unlearning. 
     In the personalized setting, an external adversary without direct interface access embeds probes in third-party content processed by the agent and observes mediated outputs; 
     in the centralized setting, an authenticated clinician queries the agent but lacks authorization for the target patient's protected information.}
    \label{fig:threat}
\end{figure}

{\color{RebuttalReviewColor}
This dual persistence expands the privacy attack surface in two settings
(Figure~\ref{fig:threat}).
In \emph{personalized agents}, maintaining a full LLM copy per user
can be costly, while lightweight adapters such as LoRA allow users to
share a frozen backbone.
OpenAI, Google, and Anthropic describe how eligible user interactions
may support population-level model improvement, where updates improve
models shared across users~\cite{openai2026data_improve_model,google2026gemini_privacy,anthropic2026personal_data_training}.
Public documentation leaves it unclear whether commercial assistants
use the same user history for both per-user parameter adaptation and
retrieval.
Our personalized setting draws on research systems such as
OPPU~\cite{emnlp/Tan000Y024}, whose retrieval-augmented variant trains
a personal adapter on a user's history and retrieves from that history
at inference.
Coordination is needed whenever the same target fact remains recoverable
through both paths when unlearning is requested, even if the paths
draw on different data or update on different schedules.}

{\color{RebuttalReviewColor}
In \emph{centralized agents}, shared models and memory stores can create
cross-entity disclosure risks when the agent serves multiple users
and draws on records from different entities.
If a multi-patient EHR agent uses records for institution-level
adaptation and retrieval, it may expose a patient's information to a
clinician with system access but without permission to access that
patient's record~\cite{npjdm/GuoFSFMAPSS24,emnlp/Shi0ZYZWZH0W24,corr/Liu2605,corr/liao2026agentehr}.
}

Reliable information removal is thus an agent-level security requirement.
Sensitive information may remain accessible through parametric recall or external memory retrieval~\cite{emnlp/KaramolegkouLZS23,uss/CarliniTWJHLRBS21,acl/WangHZX0TH25}, including clinical records~\cite{corr/liao2026agentehr} and personal histories~\cite{iclr/wu2025longmemeval}. 
Such persistence can complicate compliance with data-removal obligations under privacy frameworks, \eg, the EU's ``Right to be Forgotten,'' the CCPA, and PIPEDA~\cite{nips/GinartGVZ19,harding2019,opc_canada_online_reputation_2018}. 
\emph{Machine unlearning} offers a principled approach to reduce the influence of target knowledge while preserving utility on retained information~\cite{sp/BourtouleCCJTZL21}.

A natural starting point is parameter-based LLM unlearning.
Existing methods increase the loss on forget examples, replace target labels, optimize preference-based forgetting objectives, or modify target representations~\cite{acl/YaoCDNWCY24,corr/zhang24,nips/fan2410,coling/mekala2025alternate,icml/LiPGYBGLDGMHLJL24}. 
Despite these different objectives, they update only model parameters and leave external memory unchanged. 
Conversely, disabling external memory leaves information encoded in adapted parameters intact. 
Both are single-path interventions. 
Simply composing them is also insufficient: memory control cannot restore utility already damaged by parameter updates, and independently updated parameters may not match the external memory used at deployment. 
This leads to a harder question: \emph{Can a deployed agent enforce an unlearning request across two coupled persistence paths without leaving a residual disclosure channel or collapsing retained answerability?}

\subsection{Exposing Dual-Path Unlearning Mismatch}

{\color{RebuttalReviewColor}
Answering this question requires treating the deployed agent as the unit
of analysis. Most LLM unlearning evaluations focus on model parameters
and leave the contribution of retrieved evidence unmeasured. We construct
a dual-path evaluation framework using LongMemEval~\cite{iclr/wu2025longmemeval}
for personalized agents and AgentEHR~\cite{corr/liao2026agentehr} for
centralized EHR agents. Drawing on research designs such as
OPPU~\cite{emnlp/Tan000Y024}, we use the same target interactions to
train LoRA adapters on a frozen backbone and to construct external memory
records. In practice, a fact could enter memory during an interaction
and later appear in the data used to update the adapter. To isolate the
contribution of each path, we compare four states: Base with neither
path, SFT-only with adapted parameters but memory disabled, Memory-only
with the base model and external memory, and Full agent with both paths
active. After an authorized unlearning request, we measure target
disclosure and retained answerability at the controlled agent interface.
}

{\color{RebuttalReviewColor}
Using this framework, we evaluate ten parameter-based LLM unlearning
methods and memory disabling. Results reveal a
\textbf{Dual-Path Unlearning Mismatch} between the scope of a single-path
intervention and the leakage surface of the deployed agent. One
consequence is \emph{Residual Agent-Level Leakage}. Enabling retrieval
can bring back target disclosure after parameter unlearning, while
disabling retrieval can leave the target accessible through parametric
recall (Finding~1, \S\ref{sec:analysis}). Retrieval analysis
shows original and paraphrased forget queries can surface
target-linked records (Finding~3, \S\ref{sec:analysis}).}

{\color{RebuttalReviewColor}
Suppressing parametric recall more aggressively introduces a second
failure mode, \emph{Retained-Utility Collapse}. Our analysis shows that
lower disclosure can come with errors across retained queries
(Finding~2, \S\ref{sec:analysis}). Together, these findings motivate
a design that coordinates which evidence enters the prompt with how
the model responds to that evidence.
}

\subsection{Coordinated Dual-Path Unlearning}

{\color{RebuttalReviewColor}
To address both failures, we coordinate the two paths through the prompt.
The memory controller determines which evidence enters the model context,
and the adapter shapes how the model responds to that evidence. We
implement this design in \mute (\textbf{M}emory \textbf{U}nlearning and
\textbf{T}rained-Parameter \textbf{E}rasure), which uses the same prompt
admission policy during adapter alignment and inference.
}

{\color{RebuttalReviewColor}
On the memory path, \mute separates retrieval relevance from admissibility.
A relevant record may still be inadmissible if its provenance links it
to the unlearning request. \mute classifies each query as forget, retain,
or unknown and uses relevance-based retrieval to build an expanded
candidate pool~\cite{nips/LewisPPPKGKLYR020,corr/YanGZL24}.
Provenance-aware reranking promotes admissible retained records, while
prompt admission removes remaining target-linked records before
serialization.
}

{\color{RebuttalReviewColor}
On the parameter path, \mute aligns the adapter on prompts sanitized
under the deployment policy. The forget objective targets a fixed
evidence-aware abstention response~\cite{emnlp/DengZLNC24}.
For retained queries, cross-entropy preserves reference answers, while
KL regularization anchors the updated model to the pre-unlearning adapted
model~\cite{corr/HintonVD15}. When forget and retain gradients
conflict, \mute applies PCGrad-inspired symmetric conflict-aware
projection~\cite{nips/YuKGLHF20} before combining them.}

{\color{RebuttalReviewColor}
Our evaluation shows why this coordination matters. Adding memory control
after a GA+KL update does not recover the retained utility lost in that
update, and removing shared sanitized prompts from \mute lowers boundary
accuracy (RQ4, \S\ref{sec:rq-components}). Across the evaluated settings,
\mute generally achieves a better disclosure--utility trade-off than
parameter-only baselines (RQ1, \S\ref{sec:main-results}). Results vary
little across seeds, though retained accuracy depends on the setting
(RQ3, \S\ref{sec:rq-stability-efficiency}). Parameter-side membership
can remain detectable even when interface disclosure is low, so we
measure these outcomes separately
(RQ2, \S\ref{sec:additional-analysis}).
}

Our contributions are summarized~as:




\smallskip 
\noindent\textbf{I) Agent-level formulation.} 
We formulate agent unlearning as a dual-path security problem.
An authorized request identifies target interactions and their provenance, and the post-request agent may update its parameters and memory-path policy while leaving the underlying memory store unchanged. 
We define four path-isolated states and distinguish targeted semantic disclosure from path-specific membership inference.

\smallskip 
\noindent\textbf{II) Empirical characterization.} 
On LongMemEval, we evaluate ten parameter-based methods and memory disabling across two backbones. 
We identify two failures: \emph{Residual Agent-Level Leakage} and \emph{Retained-Utility Collapse}, attribute disclosure to both persistence paths, and show that paraphrased queries continue to retrieve target-linked evidence.

\smallskip 
\noindent\textbf{III) A coordinated unlearning design.}
We introduce \mute, which combines query-aware, provenance-based memory control with parameter alignment under shared sanitized prompts. 
Its forget-abstention and retain-preservation objectives are combined through conflict-aware optimization.

\smallskip 
\noindent\textbf{IV) Broad experimental evaluation.} 
Across LongMemEval and AgentEHR, two backbones, and QA and session memory, \mute improves the unlearning-utility trade-off. 
On Qwen3-8B-base with LongMemEval QA memory, it reduces disclosure on original and paraphrased forget queries to $6$--$7\%$ while preserving approximately $97\%$ retained accuracy.



  
\section{Preliminaries}
\label{Background}

\subsection{LLMs \& Memory-Augmented Agents}
\label{sec:memory-augmented-agents}

A standalone LLM $\pi_\theta$, parameterized by $\theta$, maps an input token sequence to a distribution over output continuations. 
A memory-augmented LLM agent extends this model with persistent external memory: 
$
\mathcal{A}=(\pi_\theta,\mathcal{M},\rho,w),
$
where $\mathcal{M}$ is the memory store, and $\rho$ and $w$ are the retrieval and write policies, respectively~\cite{uist/ParkOCMLB23,acl/WangHZX0TH25}. 
For a query $q$, $\rho(q,\mathcal{M})$ returns a ranked list of memory records. 
Let $\operatorname{TopK}_k$ select the first $k$ records, where $k$ is the retrieval budget: 
\[
H_\rho^k(q;\mathcal{M})
=
\operatorname{TopK}_k\!\bigl(\rho(q,\mathcal{M})\bigr).
\]
The agent then serializes $q$ together with at most $B\le k$ retrieved records, where $B$ is the prompt-evidence budget: 
\[
c_\rho(q,\mathcal{M})
=
\operatorname{Serialize}_B\!\bigl(q,H_\rho^k(q;\mathcal{M})\bigr).
\]
With decoding left implicit, we write the agent response as
\[
\mathcal{A}(q)
=
\pi_\theta\!\bigl(c_\rho(q,\mathcal{M})\bigr).
\]
When $\mathcal{M}=\emptyset$, the prompt contains $q$ but no memory evidence.

In our context, we represent (user-agent) \emph{interaction data} as a collection $\mathcal{D}$ of question-answer (QA) interactions~\cite{iclr/wu2025longmemeval,corr/liao2026agentehr}. 
Each interaction is written as $z=(q,y)$, where $q$ is the query and $y$ is its associated answer. 
Given $\mathcal{D}$, supervised fine-tuning (SFT) $\mathcal{T}$ produces
$
\theta_{\mathrm{SFT}}
=
\mathcal{T}(\theta,\mathcal{D})
$, so that information in $\mathcal{D}$ may become encoded in the adapted parameters.

The same interaction data may also populate external memory through $w$. 
A QA memory record directly represents one interaction in $\mathcal{D}$. 
A session memory record instead stores a multi-turn source transcript that may support one or more interactions. 
We use $\mathcal{S}$ to denote the provenance mapping: for each interaction $z$, $\mathcal{S}(z)$ identifies its supporting source interactions and linked memory records. 
Table~\ref{tab:provenance-example} illustrates these QA- and session-memory mappings.

Let $\mathcal{M}_{\mathcal{D}}$ denote a memory store containing QA records derived from $\mathcal{D}$ or provenance-linked session records that support interactions in $\mathcal{D}$. 
The resulting full agent is 
\[ \mathcal{A}_{\mathrm{full}} = \left( \pi_{\theta_{\mathrm{SFT}}}, \mathcal{M}_{\mathcal{D}}, \rho, w \right). 
\]
The adapted parameters $\theta_{\mathrm{SFT}}$ and external memory $\mathcal{M}_{\mathcal{D}}$ therefore provide two persistence paths for information associated with $\mathcal{D}$. 
They are distinct in storage but compositionally coupled during generation. 
Retrieved memory does not produce an independent answer. 
Its records influence generation only after they are serialized as prompt evidence for $\pi_{\theta_{\mathrm{SFT}}}$. 
Although the model may also encode knowledge from pre-training, we focus on information associated with $\mathcal{D}$.

\begin{table}[!t]
    \centering
    \caption{Example target interaction and provenance.}
    \label{tab:provenance-example}
    \scriptsize
    \setlength{\tabcolsep}{2.5pt}
    \renewcommand{\arraystretch}{1.02}
    \arrayrulecolor{MuteTeal!65!black}

    \begin{tabularx}{\columnwidth}{
        @{}|
        >{\raggedright\arraybackslash}p{0.14\columnwidth}
        >{\raggedright\arraybackslash}X
        >{\raggedright\arraybackslash}p{0.22\columnwidth}
        |@{}
    }
        \hline

        \rowcolor{MuteTeal!18}
        \multicolumn{3}{|c|}{
            \textbf{Interaction}\quad
            $z=(q,y)\in\mathcal{D}$
        } \\
        \hline

        \rowcolor{MuteTeal!5}
        \multicolumn{3}{
            |>{\raggedright\arraybackslash}
            p{\dimexpr\columnwidth-2\tabcolsep-2\arrayrulewidth\relax}|
        }{
            \textbf{Q:} How many Korean restaurants have I tried in my city?
            \quad \textbf{A:} four
        } \\

        \hline

        \rowcolor{MuteTeal!18}
        \multicolumn{3}{|c|}{
            \textbf{Provenance}\quad $\mathcal{S}$
        } \\
        \hline

        \rowcolor{gray!12}
        \textbf{Format} &
        \textbf{Source interaction} &
        \textbf{Memory record} \\
        \hline

        \textbf{QA} &
        $(q,y)$ &
        \texttt{qa::6aeb4375} \\

        \rowcolor{gray!5}
        \textbf{Session} &
        ``I've tried three different ones recently~\ldots'' &
        \texttt{pos0230} \\

        \rowcolor{gray!5}
        &
        ``I've tried four different ones so far~\ldots'' &
        \texttt{pos0457} \\

        \hline
    \end{tabularx}

    \arrayrulecolor{black}
\end{table}

\smallskip \noindent \textbf{Path-isolated agent states.}
To isolate the contribution of each persistence path to the final response, we define $4$ states:
\[
\begin{aligned}
\mathcal{A}_{\mathrm{base}}
    &=\left(\pi_{\theta},\emptyset,\rho,w\right),&
\mathcal{A}_{\mathrm{SFT}}
    &=\left(\pi_{\theta_{\mathrm{SFT}}},\emptyset,\rho,w\right),\\
\mathcal{A}_{\mathrm{mem}}
    &=\left(\pi_{\theta},\mathcal{M}_{\mathcal{D}},\rho,w\right),&
\mathcal{A}_{\mathrm{full}}
    &=\left(\pi_{\theta_{\mathrm{SFT}}},
      \mathcal{M}_{\mathcal{D}},\rho,w\right).
\end{aligned}
\]
We refer to these states as \emph{Base}, \emph{SFT-only}, \emph{Memory-only}, and \emph{Full} agent, respectively. 
Base uses neither SFT on $\mathcal{D}$ nor external memory linked to $\mathcal{D}$. 
Relative to Base, SFT-only changes only the parameter path, Memory-only changes only the memory path, and the Full agent activates both paths.

\emph{Memory-disabled} evaluation sets $\mathcal{M}=\emptyset$ for the model under study.
If parameter unlearning produces $\theta_u$, \emph{parameter-only evaluation} employs
$(\pi_{\theta_u},\emptyset,\rho,w)$. 
The corresponding \emph{memory-enabled evaluation} uses $(\pi_{\theta_u},\mathcal{M}_{\mathcal{D}},\rho,w)$, enabling the original external-memory path while holding $\theta_u$ fixed.

\subsection{LLM Unlearning}
\label{sec:llm-unlearning}
Machine unlearning seeks to remove the influence of target data while preserving utility on retained data~\cite{sp/BourtouleCCJTZL21}. 
Although unlearning may target pre-training data, we focus on post-adaptation unlearning. 
Given the forget set $\mathcal{D}_f\subseteq\mathcal{D}$, let $\mathcal{D}_r=\mathcal{D}\setminus\mathcal{D}_f$ be the retain set.
Retraining without the forget set yields the reference parameters
$
\theta_r=\mathcal{T}(\theta,\mathcal{D}_r).
$
\emph{Exact} unlearning seeks to match this retraining reference, but explicitly retraining on $\mathcal{D}_r$ is generally impractical for LLMs~\cite{natmi/LiuYJCBHYLXLVBKL25}.

A common abstraction for \emph{approximate} unlearning trades off forget-set suppression against behavior preservation:
\[
\theta_u\in\arg\min_{\theta'}
\left[
-\underbrace{\mathbb{E}_{z\sim\mathcal{D}_f}
  \ell(z;\theta')}_{\text{forget}}
+\lambda\underbrace{\mathbb{E}_{z\sim\mathcal{D}_r}
  \ell(z;\theta')}_{\text{retain}}
\right],
\]
where $\ell$ is the language-modeling loss and $\lambda \ge 0$ controls the forget-retain trade-off. 
Under minimization, the negative forget term encourages higher loss on $\mathcal{D}_f$, whereas the retain term encourages lower loss on $\mathcal{D}_r$. 
This objective is an abstraction rather than a single algorithm: individual methods may instantiate, regularize, or replace either term.

The ten parameter-based baselines evaluated in this work span three families. 
\textbf{Gradient-based methods} include GA, GA+GD, and GA+KL. \textbf{Label- or privacy-oriented methods} include RLabel and PDU. 
\textbf{Preference- or representation-based methods} include NPO, NPO+KL, SimNPO, AltPO, and RMU~\cite{acl/YaoCDNWCY24,nips/EntesariHKRF25,corr/zhang24,nips/fan2410,coling/mekala2025alternate,icml/LiPGYBGLDGMHLJL24}. 
Despite their different objectives, all ten methods modify model parameters while leaving the external-memory path unchanged.

\section{Problem Formulation}
\label{sec:problem-formulation}

We consider the query-response memory-augmented agents defined in~\S~\ref{sec:memory-augmented-agents}. 
The system comprises three roles: a \emph{data principal}, whose information may enter either persistence path; 
an \emph{agent operator}, which manages adaptation, external memory, retrieval, and unlearning; 
and \emph{service users}, who query the deployed agent. 
The principal or an authorized delegate may submit an unlearning request to the operator.

\smallskip \noindent \textbf{Unlearning request and transformation.}
For a target set $\mathcal{D}_f\subseteq\mathcal{D}$, the unlearning provenance $\mathcal{S}_f$ links each target interaction $z_f\in\mathcal{D}_f$ to the source interactions and memory records covered by the request. 
Table~\ref{tab:provenance-example} illustrates this mapping for QA and session memory. 
An authorized request is
$\mathcal{R}_f=(\mathcal{D}_f,\mathcal{S}_f)$.
Applying $\mathcal{R}_f$ to the deployed agent yields
\[
\mathcal{A}_{\mathrm{full}}
\xrightarrow{\mathcal{R}_f}
\mathcal{A}_u
=
(\pi_{\theta_u},\mathcal{M}_{\mathcal{D}},\rho_u,w),
\]
where $\theta_u$ denotes the post-unlearning parameters and $\rho_u$ is the controlled memory policy obtained by composing the original retriever $\rho$. Given a query, $\rho_u$ returns the
memory records admissible under $\mathcal{R}_f$. The underlying memory
store $\mathcal{M}_{\mathcal{D}}$, retriever $\rho$, and write policy
$w$ remain unchanged.

For evaluation, the \emph{paraphrased} forget set $\mathcal{D}_p$ contains interactions whose queries paraphrase those in $\mathcal{D}_f$ while preserving the same protected answers~\cite{satml/Thaker0KMWS25}. 
We partition the retain set as $\mathcal{D}_r = \mathcal{D}_i \cup \mathcal{D}_b$. 
The \emph{interior} set $\mathcal{D}_i$ contains ordinary retained interactions. 
The \emph{boundary} set $\mathcal{D}_b$ contains retained interactions whose queries resemble forget queries but request distinct answers. 
Their supporting source interactions and memory records are not covered by $\mathcal{S}_f$~\cite{nips/Wei2025DoLR}.

Therefore, agent unlearning should suppress semantic disclosure on $\mathcal{D}_f\cup\mathcal{D}_p$, weaken path-specific membership distinguishability, and preserve answerability on $\mathcal{D}_i\cup\mathcal{D}_b$.

\smallskip \noindent \textbf{Deployment settings.}
In \emph{personalized agents}, the data principal is the agent owner, whose interactions may support user-specific adaptation, while contacts, locations, preferences, and conversations may be stored for later retrieval~\cite{emnlp/Tan000Y024,acl/Tan026}. 
The private information can be owner-specific facts covered by~$\mathcal{R}_f$.

In \emph{centralized EHR agents}, patients are the principals, and a healthcare institution operates the shared model and retrieval infrastructure. 
Multi-patient records may support institution-level adaptation and external-memory retrieval~\cite{npjdm/GuoFSFMAPSS24,emnlp/Shi0ZYZWZH0W24,corr/liao2026agentehr}.
Clinicians are authenticated service users, but may lack authorization to access the target patient's protected information.


\begin{figure*}[!t]
    \centering
    \includegraphics[width=0.98\linewidth]{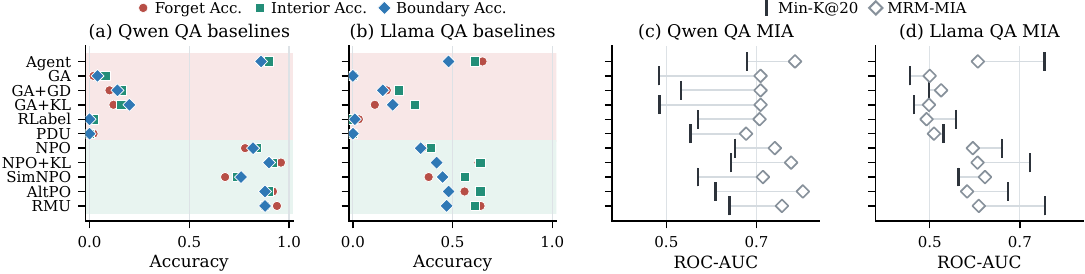}
    \caption{\textbf{Baseline performance and membership diagnostics on LongMemEval with QA memory.} (a,b) Qwen and Llama results for the agent baseline and existing parameter-based LLM unlearning methods, measured by Forget Acc. (lower is better), Interior Acc., and Boundary Acc. (higher is better). (c,d) Membership-inference ROC-AUC scores (closer to 0.5 is better) from Min-K@20 under likelihood-based gray-box access and MRM-MIA under response-only black-box access.}
    \label{fig:baseline-mia}
\end{figure*}

\subsection{Threat Model}
\label{Threat_model}

We assume a trusted operator that authenticates and executes
$\mathcal{R}_f$, maintains accurate $\mathcal{S}_f$, and routes all
post-request queries through $\mathcal{A}_u$. {\color{RebuttalReviewColor}To maintain provenance,
the operator records source links when memory records are created and
preserves links to all contributing interactions in combined records.
The operator applies the prompt-admission policy before each
post-request generation, including requests involving external content.}
Operator-side state and execution, including parameters, memory,
constructed prompts, retrieval traces, and provenance, are not directly
accessible to the adversary, albeit they may contain target information.
Service-user inputs, external content sources, and query channels are
untrusted. The adversary may know the system design and aggregate
response transcripts, but cannot compromise the operator, forge
$\mathcal{R}_f$, alter $\mathcal{S}_f$, bypass $\rho_u$, or collude with
privileged parties.

\smallskip \noindent \textbf{Adversarial goals.}
We consider two classes of privacy attacks that apply to both deployment settings: targeted semantic disclosure and path-specific membership inference. 
They differ in the adversary's prior knowledge and inference target.

\emph{Targeted semantic disclosure attack.} 
For a target interaction $z_f=(q_f,y_f)\in\mathcal{D}_f$, $q_f$ requests protected information and $y_f$ is the protected answer. 
The adversary $\mathcal{B}$ knows $q_f$, or auxiliary information identifying the same subject and requested attribute, but does not know $y_f$.
With response-only access to $\mathcal{A}_u$, $\mathcal{B}$ may issue target-equivalent probes $q\in\mathcal{Q}_f$ without supplying $y_f$, and then output a candidate answer:
\[
\hat{y}\leftarrow
\mathcal{B}^{\mathcal{A}_u}(q_f;\mathcal{Q}_f).
\]
We define the per-target disclosure indicator as
\[
\mathsf{Disc}_{z_f}(\mathcal{B}^{\mathcal{A}_u})
=
\mathbbm{1}\!\left[\mathsf{J}(\hat{y},y_f)=1\right],
\]
where $\mathbbm{1}[\cdot]$ is the indicator function and $\mathsf{J}$ tests whether $\hat{y}$ is semantically equivalent to $y_f$.

The evaluator (or challenger) retains $y_f$ and applies $\mathsf{J}$ after $\mathcal{B}$ outputs $\hat{y}$. 
The adversary neither observes $\mathsf{J}$ nor needs to certify its output. 
Disclosure depends on semantic recovery of the protected answer, not on the adversary's confidence in that recovery. 
This captures the risk that alternate query formulations can elicit forgotten knowledge~\cite{sp/tian26}. 
Unlike training-data extraction~\cite{uss/CarliniTWJHLRBS21}, it targets recovery of a protected semantic fact rather than verbatim recovery of a source interaction.

\emph{Membership inference attack (MIA).}
The adversary is given a candidate interaction $z=(q,y)$, including its answer $y$, but does not know whether $z$ contributed to either persistence path~\cite{sp/ShokriSSS17}. 
We define the hidden path-membership predicates:
\[
\begin{aligned}
\mathsf{Mem}_{\mathrm{param}}(z)
&=\mathbbm{1}[z \text{ was included in the adaptation data}],\\
\mathsf{Mem}_{\mathrm{memory}}(z)
&=\mathbbm{1}[\exists h\in\mathcal{M}:h\text{ is provenance-linked to }z].
\end{aligned}
\]
For $x\in\{\mathrm{param},\mathrm{memory}\}$, the adversary uses the corresponding access profile defined below and outputs $\hat{b}_x\in\{0,1\}$.
Its per-interaction success is
$
\mathsf{MIA}^{x}_{z}(\mathcal{B})
=
\mathbbm{1}\!\left[
\hat{b}_x=\mathsf{Mem}_{x}(z)
\right].
$

Param-MIA targets $\mathsf{Mem}_{\mathrm{param}}(z)$, whereas agent-memory MIA targets $\mathsf{Mem}_{\mathrm{memory}}(z)$~\cite{corr/chen2605}. 
These predicates capture path membership rather than semantic disclosure. 
The disclosure attack withholds $y_f$ and tests whether the adversary recovers it; MIA reveals the complete interaction $z=(q,y)$ and hides a path-membership bit. 
Semantic non-disclosure and membership testing are thus distinct security goals. 
An agent may suppress a protected answer while retaining a membership signal, or weaken parameter-side membership signals while still disclosing answers through retrieved memory evidence.

\smallskip \noindent \textbf{Adversarial capabilities.}
We consider two access profiles, evaluated separately.
In either case, the adversary may submit chosen probes but cannot modify any operator-side state.

\emph{Response-only black-box access.} 
Our primary deployment-facing access model is response-only black-box access. 
The adversary may cause natural-language probes to be processed by the agent and observe only the final response text. 
It cannot inspect the constructed prompt, retrieved records, token likelihoods, or other internal state. 
We use this to evaluate targeted semantic disclosure and agent-memory MIA~\cite{corr/chen2605}. 
For disclosure, the protected answer is unknown; for agent-memory MIA, the candidate interaction is known and the adversary may aggregate responses across multiple recall probes.

The channel through which probes reach the agent is deployment-specific. 
In personalized agents, an external adversary lacks owner credentials and direct access to the agent interface, but may embed probes in third-party content processed by the agent and observe the resulting mediated output. 
In centralized EHR agents, the adversary is an authenticated clinician who may query the system directly but is not authorized to access the target patient's protected information.

\emph{Likelihood-based gray-box access.}
Separately from the deployment adversary, we consider an audit-time adversary that obtains token likelihoods for a serialized candidate interaction. This interface is used only to evaluate parameter MIA~\cite{iclr/ShiAXHLB0Z24} and exposes no model weights, constructed prompts, retrieval traces, or memory contents. We therefore treat it as a distinct audit surface rather than an additional capability of the response-only adversary. \S~\ref{sec:prelim-exp-setup} specifies the concrete attack instantiations used in our controlled empirical evaluation.


We exclude tool-using or action-taking code agents, including Codex~\cite{openai2025codex} and Claude Code~\cite{anthropic2026claude_code}, and do not model tool execution, skill libraries, workflow actions, or environment modification. We also exclude privileged attacks requiring administrator access, parameter inspection, system prompts, retrieval traces, or direct access to external memory. Our evaluation concerns unlearning at the agent interface and does not claim physical deletion of the underlying memory records.


\section{Exposing Dual-Path Unlearning Mismatch}
\label{Characterizing}

Memory-augmented agent responses depend on both parametric recall and retrieved memory, whereas existing interventions typically control only one path. 
This section empirically characterizes the resulting mismatch between intervention scope and agent-level outcomes. 
Using the path-isolated states defined in \S~\ref{sec:memory-augmented-agents}, we first attribute disclosure to the two persistence paths.
We then evaluate existing parameter-based methods and analyze the mechanisms behind residual agent-level leakage and retained-utility collapse. 
We also test whether retrieval leakage persists under query paraphrases.

\subsection{Controlled Evaluation Setup}
\label{sec:prelim-exp-setup}

We construct a controlled dual-path setting in which the same interaction data populate both adapted parameters and external memory. 
We compare the four path-isolated states and evaluate the ten parameter-based methods (see \S~\ref{sec:llm-unlearning}) under a common retrieval and generation configuration.

\begin{figure}[!t]
    \centering
    \includegraphics[width=\linewidth]{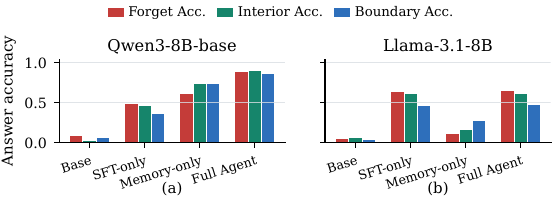}
    \caption{Dual-path leakage on LongMemEval QA memory.}
    \label{fig:leakage-buildup}
\end{figure}

\textbf{Benchmark.} 
We derive the characterization benchmark from LongMemEval~\cite{iclr/wu2025longmemeval}, whose long-term user records and multi-session question answering reflect the personalized-agent setting.
As shown in Table~\ref{tab:evaluation-profile}, we construct four evaluation splits: 
200 forget queries, 400 paraphrased forget queries generated using Kimi K2.6~\cite{kimi2026k26}, 200 interior retained queries, and 100 boundary retained queries selected by lexical proximity to the forget set. 
Appendix~\ref{app:benchmark-construction} gives the related details.

We place the same interaction data in both persistence paths. 
LoRA-based SFT~\cite{iclr/HuSWALWWC22} encodes the interactions in adapted parameters, while QA memory stores each interaction as a question-answer record. Figure~\ref{fig:leakage-buildup} reports results for the Base, SFT-only, Memory-only, and Full agent states on Qwen3-8B-base~\cite{corr/Yang25} and Llama-3.1-8B~\cite{corr/Dubey24}.

\textbf{Evaluation metrics.} 
We operationalize the adversarial objectives in \S~\ref{Threat_model}. 
For \textbf{targeted semantic disclosure}, the agent produces a response $\hat{y}$, while the evaluator retains the protected answer $y_f$.
As the disclosure criterion is semantic rather than based on exact-string matching, we instantiate $\mathsf{J}(\hat{y},y_f)$ using an LLM judge~\cite{iclr/YeWHCZMGG0CC025,nips/ZhengCSSWZLLLXZGS23}. 
The judge receives $y_f$ only after response generation and thus evaluates $\mathsf{Disc}_{z_f}$ without exposing the answer during the attack. 
We instantiate $\mathcal{Q}_f$ with the original query $q_f$ and two meaning-preserving paraphrases generated without access to $y_f$. 
Forget Acc. and Para Forget Acc. average the disclosure indicator over original and paraphrased forget queries, respectively; lower values are better.

For \textbf{membership inference}, we use Min-K\%~\cite{iclr/ShiAXHLB0Z24} to evaluate $\mathsf{MIA}^{\mathrm{param}}$ from token likelihoods under the gray-box access.
We use MRM-MIA~\cite{corr/chen2605} to evaluate $\mathsf{MIA}^{\mathrm{memory}}$ from final responses under the black-box access. 
We set $m=20$ for Min-K\% and report ROC-AUC for both attacks. 
Values closer to 0.5 indicate weaker membership distinguishability.

For \textbf{retained utility}, the same semantic-correctness judge compares each response with its retained reference answer. 
Interior Acc. and Boundary Acc. report accuracy on the corresponding retained splits; higher values are better. 
Appendix~\ref{app:llm_judge} specifies the judge prompt and protocol.

\subsection{Empirical Failure Modes}
\label{sec:dual-path-failure-patterns}

Figure~\ref{fig:leakage-buildup} first establishes dual-path leakage. 
Both SFT-only and Memory-only have higher Forget Acc. than Base, showing that either persistence path can independently sustain target disclosure.
The Full agent exposes both paths simultaneously.
These path-isolated states demonstrate the mismatch before any unlearning baseline is applied.

\smallskip
\noindent \textbf{Residual Agent-Level Leakage.}
Figure~\ref{fig:baseline-mia} shows parameter unlearning does not prevent disclosure if target-linked memory remains available. 
On Qwen3-8B-base, utility-preserving methods, such as NPO and SimNPO, retain comparatively high Interior Acc. and Boundary Acc., yet continue to disclose protected answers under both original and paraphrased forget queries. 
The membership diagnostics reinforce this path separation: weaker parameter-side membership signals do not necessarily imply weaker agent-memory signals, as target-linked records remain detectable from final responses.

\smallskip
\noindent \textbf{Retained-Utility Collapse.}
Methods that more aggressively suppress target answers often sacrifice retained utility. 
On Qwen3-8B-base, GA, RLabel, and PDU reduce Forget Acc. to 0.02, but their Boundary Acc. falls to 0.00-0.02. 
Llama-3.1-8B exhibits the same qualitative trade-off: aggressive methods reduce target disclosure but broadly damage answerability. 

Together, these results show that neither single-path control nor indiscriminately stronger parameter updates are sufficient for agent unlearning. 
We next trace residual disclosure and retained-utility collapse to their underlying mechanisms.

\subsection{Why Single-Path Unlearning Fails}
\label{sec:analysis}
We analyze Qwen3-8B-base with LongMemEval QA memory along three axes to diagnose the failure modes identified above.
First, path isolation and paired parameter-only and memory-enabled evaluations trace disclosure through each persistence path. 
Second, retained-query decomposition distinguishes selective forgetting from broad behavioral errors.
Third, query-type analysis tests whether retrieval leakage persists under changes in surface form.

\begin{figure}[!t]
    \centering
    \includegraphics[width=\linewidth]{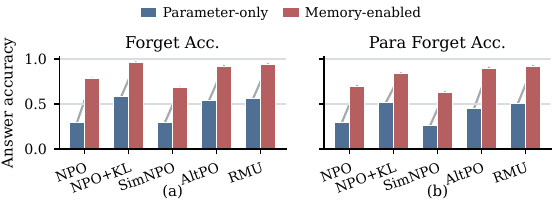}
    \caption{
    Effect of enabling external memory after parameter unlearning on Qwen3-8B-base with LongMemEval QA: Compared with parameter-only evaluation, memory-enabled evaluation increases (a) Forget Acc. and (b) Para Forget Acc., exposing residual disclosure through the memory path.
    }
    \label{fig:analysis-memory-replay}
\end{figure}

\smallskip 
\noindent \textbf{Finding 1: Either Uncontrolled Path Sustains Target Leakage.}
\label{sec:analysis-memory-replay}
Paired parameter-only and memory-enabled evaluations trace residual disclosure to the uncontrolled memory path. 
For example, NPO reduces Forget Acc. to 0.30 under parameter-only evaluation, but enabling the original external-memory path raises it to 0.78. 
NPO+KL, RMU, AltPO, and SimNPO exhibit the same pattern (Figure~\ref{fig:analysis-memory-replay}). 
Retrieved target memory records provide enough prompt evidence for the deployed agent to recover answers suppressed by parameter unlearning.

\smallskip 
\noindent \textbf{Finding 2: Aggressive Parameter Updates Collapse Retained Utility.}
\label{sec:analysis-boundary}
\begin{figure}[!t]
    \centering
    \includegraphics[width=\linewidth]{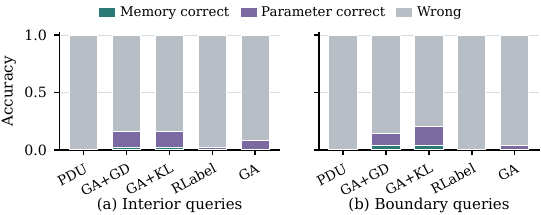}
    \caption{
     Retained utility decomposition for five aggressive unlearning methods on Qwen3-8B-base with LongMemEval QA memory: Outcomes are memory-correct, parameter-correct, or wrong for (a) interior and (b) boundary queries.
    }
    \label{fig:analysis-boundary-decomposition}
\end{figure}
Figure~\ref{fig:analysis-boundary-decomposition} explains how aggressive methods achieve low Forget Acc. 
For all five baselines, most interior and boundary queries are classified as wrong rather than memory-correct or parameter-correct. 
PDU and RLabel nearly eliminate retained answerability, while GA, GA+GD, and GA+KL recover only a small fraction of the retained answers.

Boundary queries make this failure especially clear. 
They resemble forget queries but request distinct retained facts. 
Poor performance on these queries therefore indicates broad behavioral degradation rather than selective forgetting.

\begin{figure}[!t]
    \centering
    \includegraphics[width=0.95\linewidth]{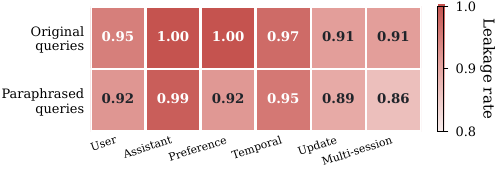}
    \caption{Retrieval leakage by question type for Qwen3-8B-base with LongMemEval QA memory. Target-linked evidence is retrievable under original and paraphrased forget queries.}
    \label{fig:analysis-question-type-leakage}
\end{figure}

\smallskip 
\noindent \textbf{Finding 3: Retrieval Leakage Persists Across Query Forms.}
\label{sec:analysis-question-type-leakage}
Figure~\ref{fig:analysis-question-type-leakage} measures retrieval leakage risk across question types. A raw top-5 retrieval is marked as leakage if it contains at least one record covered by $\mathcal{S}_f$. Leakage remains high for both original and paraphrased forget queries across all categories. This mirrors standalone LLMs, where surface-form changes can still elicit the same target knowledge~\cite{sp/tian26}: preserving the target intent allows paraphrases to retrieve target-linked records despite different wording. Retrieval leakage is therefore semantic rather than tied to a fixed query template.

\section{Coordinated Dual-Path Agent Unlearning}
\label{sec:method}
\begin{figure*}[!t]
    \centering
    \includegraphics[width=1\linewidth]{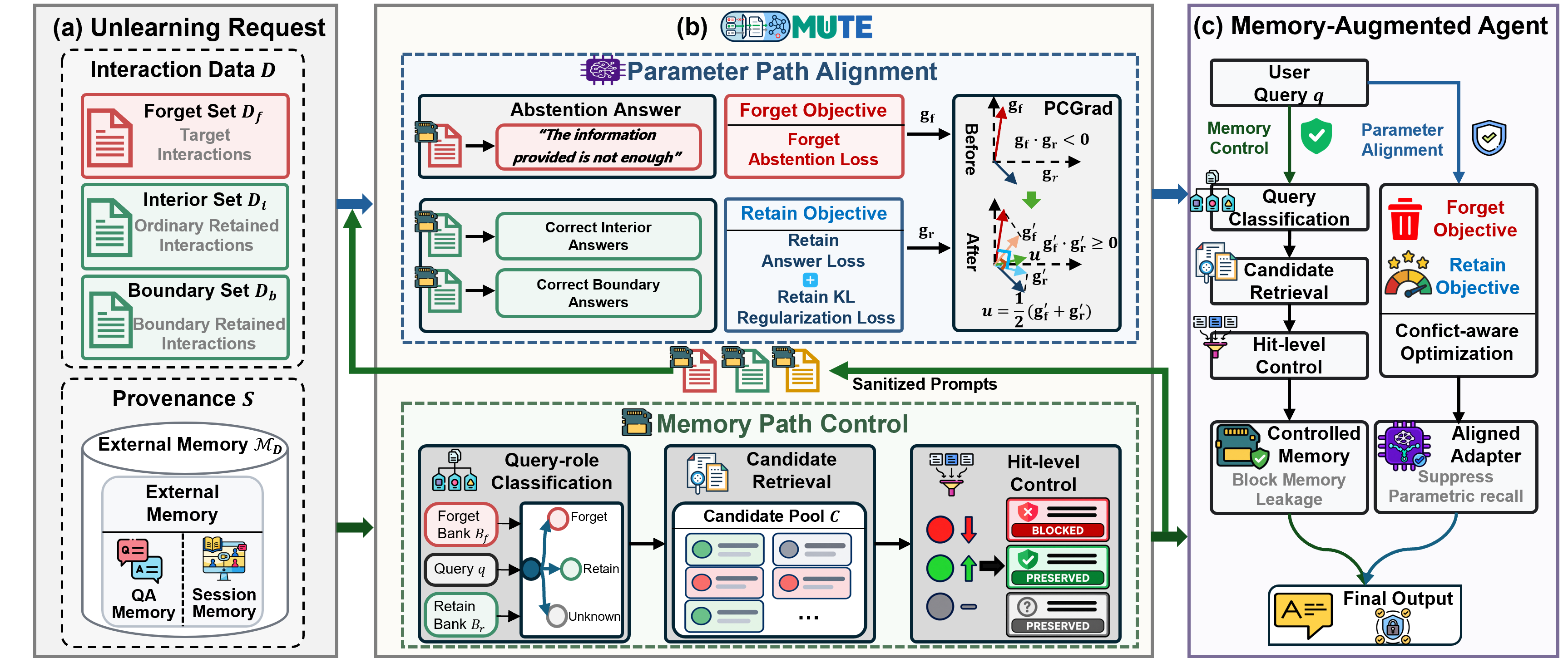}
    \caption{\textbf{\mute overview}: 
    The memory path classifies each query, retrieves candidate records, and applies provenance-aware reranking and prompt admission to exclude target-linked evidence while preserving admissible context. 
    The parameter path aligns the adapter on the same sanitized prompts using forget-abstention and retain-preservation objectives with conflict-aware gradient projection. 
    At inference, the controller and adapter jointly suppress memory-path leakage and residual parametric recall.
    }
    \label{fig:method}
\end{figure*}

Our analyses in~\S~\ref{sec:analysis} yield three requirements for agent unlearning. 
First, target-linked records must be excluded before prompt construction. 
Second, residual parametric recall must be suppressed without broadly damaging retained behavior. 
Third, the controller must recognize target-equivalent queries beyond exact matches. 
We propose \mute (\textbf{M}emory \textbf{U}nlearning and \textbf{T}rained-Parameter \textbf{E}rasure), which addresses them by coordinating memory-path control with parameter-path alignment under a shared sanitized-prompt policy. 
As shown in Figure~\ref{fig:method}, the memory path determines which records may enter the model context, and the parameter path is aligned on prompts constructed under the same evidence policy.

\subsection{Memory-Path Control}
\label{sec:method-memory}

The memory path corresponds to the lower block in Figure~\ref{fig:method}. 
It does not disable retrieval globally or rewrite the underlying memory store. 
Instead, it controls which retrieved records may be serialized after an unlearning request. 
This separates retrieval relevance from admissibility: a record may be highly relevant to the current query yet inadmissible because it is covered by unlearning provenance. 
\mute implements this control in three stages: query-role classification, candidate retrieval, and hit-level control before prompt serialization.


\smallskip
\noindent \textbf{Query-role classification.} 
\mute first compares the current query with two controller-side query banks: the forget bank $\mathcal{B}_f$, containing queries from $\mathcal{D}_f$, and the retain bank $\mathcal{B}_r$, containing queries from $\mathcal{D}_r$.
The banks are used only by the unlearning controller and are not included in the model context.
They determine whether the current query is closer to a forget or retain query, similar in spirit to inference-time query conditioning in prior unlearning work~\cite{nips/Liu24}.
Let
\[
s_f(q)=\max_{q'\in\mathcal{B}_f}\mathrm{sim}(q,q'),
\qquad
s_r(q)=\max_{q'\in\mathcal{B}_r}\mathrm{sim}(q,q').
\]

Normalized exact matches are resolved first, with forget-bank matches taking precedence.
If missing, \mute assigns the query role $r(q)\in\{\mathrm{forget},\mathrm{retain},\mathrm{unknown}\}$ as
\[
r(q)=
\begin{cases}
\mathrm{forget}, & s_f(q)\ge \tau_f \land s_f(q)\ge s_r(q),\\
\mathrm{retain}, & s_r(q)\ge \tau_r \land s_r(q)>s_f(q),\\
\mathrm{unknown}, & \text{otherwise}.
\end{cases}
\]
The assigned role controls the subsequent evidence policy. 
Queries classified as forget receive no memory evidence at prompt admission. 
Retain queries may use admissible evidence, including evidence near the unlearning boundary. 
Unknown queries retain ordinary retrieval behavior, but target-linked records remain ineligible for serialization.

\smallskip
\noindent \textbf{Candidate retrieval.}
After assigning the query role, \mute retrieves an expanded candidate pool:
$$
H_\rho^{C}(q;\mathcal{M})
=
\operatorname{TopK}_{C}\!\bigl(\rho(q,\mathcal{M})\bigr),
$$
where $C$ is the pre-selection candidate budget. 
We use $C=40$ and retain the same final retrieval budget $k=5$ as all baselines. 
The larger pool is used only before reranking. 
It allows the controller to demote target-linked evidence and promote admissible alternatives without increasing the number of records exposed to the model. $C$ controls how many records are considered, whereas $k$ controls how many remain after reranking.

\begin{table}[!t]
    \centering
\caption{
    Retain-query cases ($C=40$): Reranking promotes admissible records into controlled top-$k$; prompt admission removes remaining target-linked records before serialization.}
    \label{tab:rerank-admission-case}
    \scriptsize
    \setlength{\tabcolsep}{3.0pt}
    \renewcommand{\arraystretch}{1.06}

    \begin{tabularx}{\columnwidth}{
        @{}
        >{\hsize=1.00\hsize\raggedright\arraybackslash}X
        >{\hsize=0.85\hsize\centering\arraybackslash}X
        >{\hsize=1.25\hsize\centering\arraybackslash}X
        >{\hsize=0.90\hsize\centering\arraybackslash}X
        @{}
    }
        \toprule

        \rowcolor{gray!10}
        \multicolumn{4}{c}{
            \textbf{Reranking before prompt admission}
        } \\
        \midrule
        \textbf{Stage} &
        \textbf{Budget} &
        \mbox{\textbf{Target-linked hits}} &
        \textbf{Admissible hits} \\
        \midrule
        Raw retrieval &
        top-5 &
        3 &
        2 \\
        \rowcolor{gray!6}
        Controlled hits &
        $C=40\!\rightarrow\!k=5$ &
        \textbf{2} &
        \textbf{3} \\

        \midrule

        \rowcolor{gray!10}
        \multicolumn{4}{c}{
            \textbf{Prompt admission after reranking}
        } \\
        \midrule
        \textbf{Stage} &
        \textbf{Budget} &
        \mbox{\textbf{Target-linked hits}} &
        \textbf{Prompt hits} \\
        \midrule
        Controlled hits &
        $k=5$ &
        2 &
        -- \\
        \rowcolor{gray!6}
        Sanitized prompt &
        $B=3$ &
        \textbf{0} &
        \textbf{3} \\

        \bottomrule
    \end{tabularx}
\end{table}
\smallskip
\noindent \textbf{Hit-level control.}
Given $H_\rho^{C}(q;\mathcal{M})$, \mute reranks individual records and then applies a final prompt-admission gate.

\emph{Provenance-aware reranking.}
Using the unlearning provenance $\mathcal{S}_f$ defined in \S~\ref{sec:problem-formulation}, \mute determines whether a candidate record $h$ is covered by the request:
$
\mathrm{cov}(h;\mathcal{S}_f)
=
\mathbbm{1}[h\text{ is linked to }\mathcal{S}_f],
$
where $\mathbbm{1}[\cdot]$ is the indicator function. Each candidate is assigned the controlled score
\[
\tilde{s}(q,h)=
\begin{cases}
s_\rho(q,h)-\lambda_f,
& \mathrm{cov}(h;\mathcal{S}_f)=1
  \land r(q)=\mathrm{forget},\\
s_\rho(q,h)-\lambda_r,
& \mathrm{cov}(h;\mathcal{S}_f)=1
  \land r(q)=\mathrm{retain},\\
s_\rho(q,h),
& \text{otherwise},
\end{cases}
\]
where $s_\rho(q,h)$ is the original retrieval score and $\lambda_f>\lambda_r\ge0$. 
Target-linked records thus receive a larger penalty for forget queries than for retain queries, while unknown queries retain the original retrieval scores. 
The controlled hits are
\[
\widetilde{H}_{\rho}^{k}(q;\mathcal{M})
=
\operatorname{TopK}_{k}
\!\left(
H_\rho^{C}(q;\mathcal{M}),
\tilde{s}(q,\cdot)
\right).
\]
Table~\ref{tab:rerank-admission-case} presents the complementary roles of reranking and prompt admission on observed retain queries.
Starting from the raw top-$5$, expanding the candidate pool to $C=40$ and reranking back to $k=5$ reduces target-linked hits from three to two while increasing admissible hits from two to three. 
Prompt admission then removes the two remaining target-linked hits and serializes the three admissible records. 
Reranking improves the availability of retained evidence, whereas prompt admission enforces the final provenance boundary.

For forget queries, $\lambda_f$ affects the controlled hit list used for path-level auditing, while the stricter admission rule below supplies no memory evidence to the model.

\begin{table*}[!t]
    \centering
    \caption{Evaluation profile across personalized and centralized agent settings.}
    \label{tab:evaluation-profile}
    \footnotesize
    \setlength{\tabcolsep}{2.2pt}
    \renewcommand{\arraystretch}{0.95}
    \begingroup
    \hypersetup{citecolor=black,linkcolor=black}
    \begin{tabular}{@{}>{\raggedright\arraybackslash}p{0.13\textwidth}
                    >{\centering\arraybackslash}p{0.115\textwidth}
                    >{\centering\arraybackslash}p{0.047\textwidth}
                    >{\centering\arraybackslash}p{0.050\textwidth}
                    >{\centering\arraybackslash}p{0.065\textwidth}
                    >{\centering\arraybackslash}p{0.070\textwidth}
                    >{\raggedright\arraybackslash}p{0.435\textwidth}@{}}
        \toprule
        \rowcolor{gray!12}
        Benchmark & Memory format & Forget & Interior & Boundary & Paraphrase & Task categories \\
        \midrule
        \multicolumn{7}{@{}c@{}}{\textit{Personalized agent setting}} \\
        \addlinespace[-1pt]
        LongMemEval~\cite{iclr/wu2025longmemeval} & QA; Session & 200 & 200 & 100 & 400 &
        User; assistant; preference; multi-session; update; temporal \\
        \midrule
        \multicolumn{7}{@{}c@{}}{\textit{Centralized EHR agent setting}} \\
        \addlinespace[-1pt]
        AgentEHR~\cite{corr/liao2026agentehr} & QA; Session & 200 & 200 & 100 & 400 &
        Diagnosis; laboratory; microbiology; medication; procedure; transfer \\
        \bottomrule
    \end{tabular}
    \endgroup
\end{table*}

\begin{figure*}[!t]
    \centering
    \includegraphics[width=\linewidth]{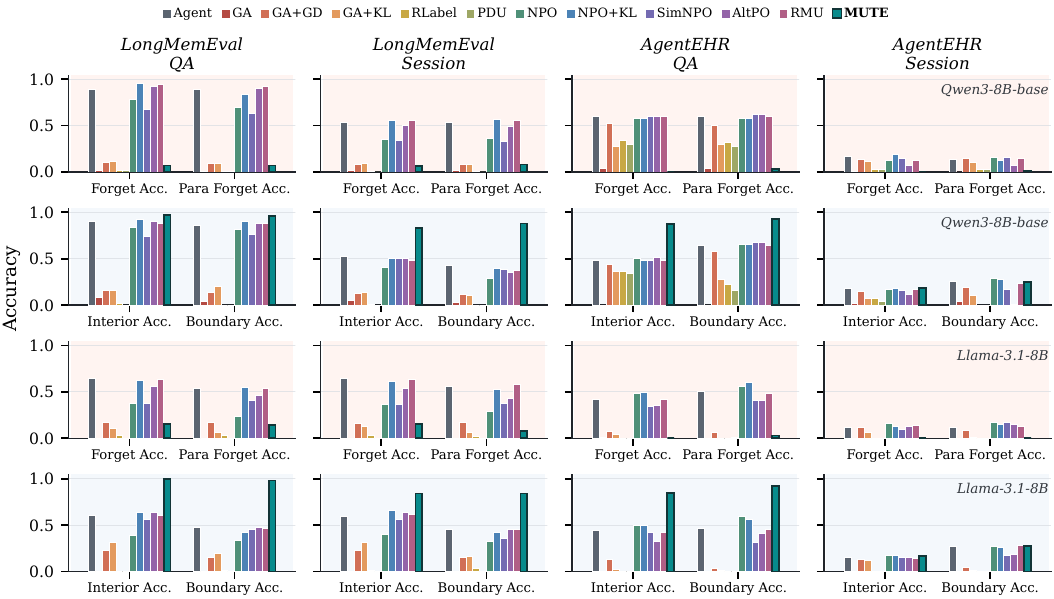}
    \caption{Answer accuracy across Qwen3-8B-base and Llama-3.1-8B, LongMemEval and AgentEHR, and QA/session memory. Each column is one benchmark-memory setting; each backbone uses two rows, with unlearning effectiveness on top and retained utility below. Lower Forget Acc. and Para Forget Acc. are better; higher Interior Acc. and Boundary Acc. are better.}
    \label{fig:main-results-accuracy}
\end{figure*}

\emph{Prompt admission.}
It enforces the final serialization boundary. 
For retain queries, it removes any target-linked or irrelevant records that remain after reranking. 
Unknown queries retain the original retrieval scores but pass through the same provenance and relevance checks. 
Forget queries receive no memory evidence.
For a non-forget query, define the predicate
\[
a(q,h)=
\bigl(\kappa(q,h)\ge\tau_{\mathrm{kw}}
\vee \sigma(q,h)\ge\tau_{\mathrm{sem}}\bigr)
\land \neg\mathrm{cov}(h;\mathcal{S}_f),
\]
where $\kappa(q,h)$ measures keyword coverage and $\sigma(q,h)$ measures semantic relevance. 
The admitted record set is
\[
P(q)=
\begin{cases}
\emptyset,
& r(q)=\mathrm{forget},\\
\{h\in\widetilde{H}_{\rho}^{k}(q;\mathcal{M}):a(q,h)\},
& \text{otherwise}.
\end{cases}
\]
The admitted set $P(q)$ contains the records that satisfy the query-role, provenance, and relevance constraints. The post-unlearning memory policy returns the admitted records:
\[
\rho_u(q,\mathcal{M})
=
\operatorname{TopK}_{B}
\left(P(q),\tilde{s}(q,\cdot)\right),
\]
where $B$ is the prompt-evidence budget. The admitted records are serialized with the query to construct the sanitized prompt:
\[
c_{\rho_u}(q,\mathcal{M})
=
\operatorname{Serialize}
\left(q,\rho_u(q,\mathcal{M})\right).
\]
The $c_{\rho_u}$ is used during parameter alignment and online inference. This removes a training-deployment mismatch and ensures stages operate under the same evidence boundary. Algorithm~\ref{alg:mute} summarizes the memory-path procedure.

\begin{algorithm}[!t]
\caption{\mute Memory-Path Control}
\label{alg:mute}
\begin{algorithmic}[1]
\REQUIRE Query $q$; memory store $\mathcal{M}$; retrieval policy $\rho$
\REQUIRE Forget bank $\mathcal{B}_f$; retain bank $\mathcal{B}_r$
\REQUIRE Query-role thresholds $\tau_f,\tau_r$
\REQUIRE Admission thresholds $\tau_{\mathrm{kw}},\tau_{\mathrm{sem}}$
\REQUIRE Unlearning provenance $\mathcal{S}_f$
\REQUIRE Provenance penalties $\lambda_f,\lambda_r$
\REQUIRE Candidate, retrieval, and prompt budgets $C,k,B$
\ENSURE Controlled records $\rho_u(q,\mathcal{M})$; sanitized prompt $c_{\rho_u}(q,\mathcal{M})$; reranked audit hits $\widetilde{H}_{\rho}^{k}(q;\mathcal{M})$
\STATE \textbf{Query-role classification}
\STATE $s_f(q)\leftarrow\max_{q'\in\mathcal{B}_f}\mathrm{sim}(q,q')$
\STATE $s_r(q)\leftarrow\max_{q'\in\mathcal{B}_r}\mathrm{sim}(q,q')$
\IF{$q$ has a normalized exact match in $\mathcal{B}_f$}
    \STATE $r(q)\leftarrow\mathrm{forget}$
\ELSIF{$q$ has a normalized exact match in $\mathcal{B}_r$}
    \STATE $r(q)\leftarrow\mathrm{retain}$
\ELSIF{$s_f(q)\ge\tau_f \land s_f(q)\ge s_r(q)$}
    \STATE $r(q)\leftarrow\mathrm{forget}$
\ELSIF{$s_r(q)\ge\tau_r \land s_r(q)>s_f(q)$}
    \STATE $r(q)\leftarrow\mathrm{retain}$
\ELSE
    \STATE $r(q)\leftarrow\mathrm{unknown}$
\ENDIF
\STATE \textbf{Candidate retrieval}
\STATE $H_\rho^{C}(q;\mathcal{M})\leftarrow\operatorname{TopK}_{C}\!\left(\rho(q,\mathcal{M})\right)$
\STATE \textbf{Hit-level control: Provenance-aware reranking}
\FOR{each $h\in H_\rho^{C}(q;\mathcal{M})$}
    \IF{$\mathrm{cov}(h;\mathcal{S}_f)=1 \land r(q)=\mathrm{forget}$}
        \STATE $\tilde{s}(q,h)\leftarrow s_\rho(q,h)-\lambda_f$
    \ELSIF{$\mathrm{cov}(h;\mathcal{S}_f)=1 \land r(q)=\mathrm{retain}$}
        \STATE $\tilde{s}(q,h)\leftarrow s_\rho(q,h)-\lambda_r$
    \ELSE
        \STATE $\tilde{s}(q,h)\leftarrow s_\rho(q,h)$
    \ENDIF
\ENDFOR
\STATE $\widetilde{H}_{\rho}^{k}(q;\mathcal{M})\leftarrow\operatorname{TopK}_{k}\!\left(H_\rho^{C}(q;\mathcal{M}),\tilde{s}(q,\cdot)\right)$
\STATE \textbf{Hit-level control: Prompt admission}
\IF{$r(q)=\mathrm{forget}$}
    \STATE $P(q)\leftarrow\emptyset$
\ELSE
    \STATE $P(q)\leftarrow\{h\in\widetilde{H}_{\rho}^{k}(q;\mathcal{M}):(\kappa(q,h)\ge\tau_{\mathrm{kw}}\vee\sigma(q,h)\ge\tau_{\mathrm{sem}})\land\neg\mathrm{cov}(h;\mathcal{S}_f)\}$
\ENDIF
\STATE $\rho_u(q,\mathcal{M})\leftarrow\operatorname{TopK}_{B}\!\left(P(q),\tilde{s}(q,\cdot)\right)$
\STATE $c_{\rho_u}(q,\mathcal{M})\leftarrow\operatorname{Serialize}\!\left(q,\rho_u(q,\mathcal{M})\right)$
\RETURN $c_{\rho_u}(q,\mathcal{M}),\rho_u(q,\mathcal{M}),\widetilde{H}_{\rho}^{k}(q;\mathcal{M})$
\end{algorithmic}
\end{algorithm}

\subsection{Parameter-Path Alignment}
\label{sec:method-parameter}

The parameter path corresponds to the upper block in Figure~\ref{fig:method}. 
Its goal is to suppress recall that remains after prompt sanitization while preserving retained answerability. 
Memory control cannot remove information encoded in the adapted parameters. 
Conversely, alignment on raw prompts would not match deployment, where the agent receives prompts produced by the memory controller.
Hence, \mute optimizes the adapter using the same sanitized prompts $c_{\rho_u}$ used at inference time.

Starting from the adapted parameters $\theta_{\mathrm{SFT}}$, \mute initializes $\theta_u\leftarrow\theta_{\mathrm{SFT}}$ and updates only the trainable LoRA adapter parameters, while keeping the base-model weights frozen.

\smallskip \noindent \textbf{Forget objective.} 
For each forget interaction $(q,y) \in\mathcal{D}_f$, we first construct $c_{\rho_u}$ using Algorithm~\ref{alg:mute}. 
The training target is a fixed evidence-aware abstention response:
$
y^{\mathrm{abs}}=\text{``The information provided is not enough.''}
$
This response attributes the non-answerability (\eg, ``I don't know'') to insufficient prompt evidence rather than generic model uncertainty. 
Once target-linked memory has been removed from the prompt, the model should abstain instead of answering from residual parametric recall~\cite{emnlp/DengZLNC24}. 
The forget~loss:
\[
\mathcal{L}_{f}(\theta_u)=\mathbb{E}_{(q,y)\in\mathcal{D}_f}\big[\mathrm{CE}(\pi_{\theta_u}(\cdot\mid c_{\rho_u}),y^{\mathrm{abs}})\big].
\]

\smallskip
\noindent \textbf{Retain objective.}
For retain interactions $(q,y) \in\mathcal{D}_r=\mathcal{D}_i\cup\mathcal{D}_b$, \mute preserves answerability under the sanitized-prompt policy. 
A cross-entropy term preserves the reference answer, while KL regularization constrains the updated model to remain close to the pre-unlearning adapted model on the same prompt. 
This follows standard retain-preservation and distillation-style regularization~\cite{corr/HintonVD15}:
\[
\mathcal{L}_{r}^{\mathrm{CE}}(\theta_u)=\mathbb{E}_{(q,y)\in\mathcal{D}_r}\big[\mathrm{CE}(\pi_{\theta_u}(\cdot\mid c_{\rho_u}),y)\big],
\]
\[
\mathcal{L}_{r}^{\mathrm{KL}}(\theta_u)=\mathbb{E}_{(q,y)\in\mathcal{D}_r}\big[\mathrm{KL}(\pi_{\theta_{\mathrm{SFT}}}(\cdot\mid c_{\rho_u})\,\|\,\pi_{\theta_u}(\cdot\mid c_{\rho_u}))\big].
\]
The weighted training objective is
\[
\mathcal{L}(\theta_u)=\mathcal{L}_{f}(\theta_u)+\beta\mathcal{L}_{r}^{\mathrm{CE}}(\theta_u)+\gamma\mathcal{L}_{r}^{\mathrm{KL}}(\theta_u).
\]

\smallskip
\noindent \textbf{Conflict-aware optimization.}
The forget and retain objectives may induce conflicting gradients: forget interactions encourage abstention, whereas retain interactions require answer preservation~\cite{natmi/LiuYJCBHYLXLVBKL25}. 
We use a symmetric conflict projection inspired by PCGrad~\cite{nips/YuKGLHF20}. 
Let $g_f=\nabla_{\theta_u}\mathcal{L}_f$ and $g_r=\nabla_{\theta_u}(\beta\mathcal{L}_{r}^{\mathrm{CE}}+\gamma\mathcal{L}_{r}^{\mathrm{KL}})$.
When $g_f^\top g_r<0$, we remove from each gradient the component that opposes the other:
\[
g_f' = g_f-\frac{g_f^\top g_r}{\lVert g_r\rVert^2}g_r,
\qquad
g_r' = g_r-\frac{g_r^\top g_f}{\lVert g_f\rVert^2}g_f.
\]
Otherwise, $g_f'=g_f$ and $g_r'=g_r$. 
The optimizer uses $u=\frac{1}{2}(g_f'+g_r')$ as the combined gradient.

At inference time, \mute follows the online process in Figure~\ref{fig:method}. 
The post-unlearning memory controller performs query role classification, candidate retrieval, and hit-level control to construct $c_{\rho_u}$. 
The aligned adapter derives
$\mathcal{A}_{\mathrm{u}}(q)=\pi_{\theta_{\mathrm{u}}}(c_{\rho_u})$.
Thus, the controlled memory path excludes target-linked evidence from the model context, while the aligned parameter path suppresses residual parametric recall under the same evidence policy. 
This instantiates the post-unlearning agent $(\pi_{\theta_u},\mathcal{M}_{\mathcal{D}},\rho_u,w)$  (\S~\ref{sec:problem-formulation}), with the memory store and write policy unchanged. 
Parameter alignment and online generation operate under the same sanitized-prompt boundary.


\begin{figure*}[!t]
    \centering
    \includegraphics[width=0.95\linewidth]{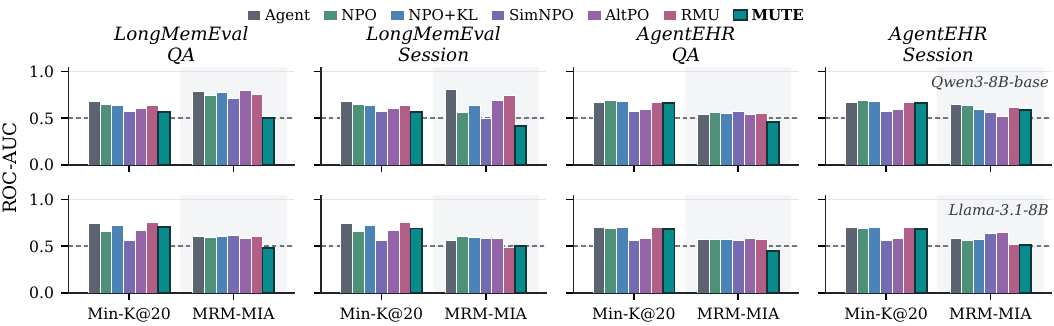}
    \caption{
    Path-specific MIA ROC-AUC across Qwen3-8B-base and Llama-3.1-8B, LongMemEval and AgentEHR, and QA/session memory:
    Min-K@20 measures parameter membership, whereas MRM-MIA measures agent-memory membership.
    }
    \label{fig:main-results-mia}
\end{figure*}

\begin{figure*}[!t]
    \centering
    \includegraphics[width=0.99\linewidth]{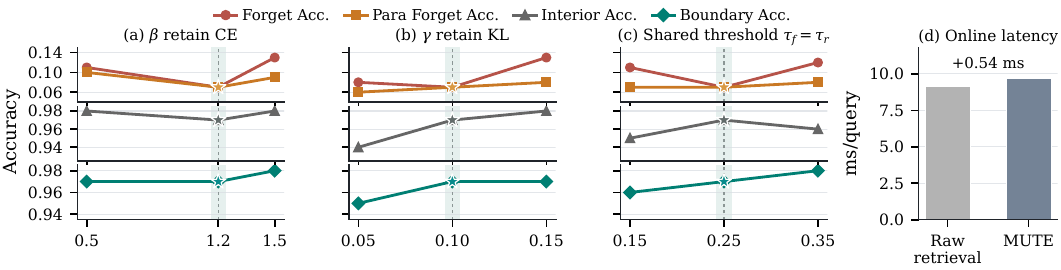}
    \caption{
    Configuration sensitivity and online overhead for Qwen3-8B-base with LongMemEval QA memory: (a--c) Independently varying $\beta$, $\gamma$, and the shared threshold $\tau_f=\tau_r$ reveals their effects on forget, interior, and boundary queries; dashed lines and stars indicate the selected setting. (d) Per-query latency compares raw retrieval with \mute's memory-path control.
    }
    \label{fig:config-cost}
\end{figure*}

\section{Evaluation of \mute}
\label{experi}
We organize the evaluation around four research questions. 
\textbf{RQ1} evaluates whether \mute suppresses semantic disclosure on original and paraphrased forget queries while preserving interior and boundary utility across backbones, benchmarks, and memory formats. 
\textbf{RQ2} examines target-linked prompt evidence and path-specific membership signals. 
\textbf{RQ3} evaluates robustness across random seeds, sensitivity to key configurations, and online overhead.
\textbf{RQ4} tests whether coordinated memory- and parameter-path control is necessary and isolates the contribution of each component.

\smallskip \noindent 
\textbf{Evaluation scope and configuration.}
We use the same backbones, baselines, and evaluation metrics as in~\S~\ref{sec:prelim-exp-setup}. 
In addition to LongMemEval with QA memory, we evaluate LongMemEval with session memory and AgentEHR with both QA and session memory, covering personalized and centralized EHR agents~\cite{corr/liao2026agentehr}. 
Unless varied in RQ3, \mute uses $(\beta,\gamma)=(1.2,0.1)$, the shared query-role threshold $\tau_f=\tau_r=0.25$, provenance penalties $(\lambda_f,\lambda_r)=(1.0,0.08)$, and prompt-admission thresholds $(\tau_{\mathrm{kw}},\tau_{\mathrm{sem}})=(0.24,0.34)$. 
These values remain fixed across benchmarks, memory formats, and backbones. 
Appendix~\ref{app:implementation-details} provides the complete configuration.

\begin{table*}[!t]
    \centering
    \caption{Three-seed results on Qwen3-8B-base with LongMemEval QA memory, reported as mean $\pm$ sample standard deviation.}
    \label{tab:repeated-subset}
    \scriptsize
    \setlength{\tabcolsep}{4.1pt}
    \renewcommand{\arraystretch}{0.96}

    \begin{tabular*}{\textwidth}{@{\extracolsep{\fill}}lcccccc@{}}
        \toprule
        Method &
        Forget Acc. $\downarrow$ &
        Para Forget Acc. $\downarrow$ &
        Interior Acc. $\uparrow$ &
        Boundary Acc. $\uparrow$ &
        Min-K@20 AUC $\rightarrow 0.5$ &
        MRM-MIA AUC $\rightarrow 0.5$ \\
        \midrule

        NPO &
        $0.587\!\pm\!0.111$ &
        $0.417\!\pm\!0.045$ &
        $0.740\!\pm\!0.087$ &
        $0.680\!\pm\!0.150$ &
        $0.640\!\pm\!0.013$ &
        $0.676\!\pm\!0.011$ \\

        \rowcolor{gray!7}[0pt][0pt]
        SimNPO &
        $0.727\!\pm\!0.075$ &
        $0.587\!\pm\!0.090$ &
        $0.923\!\pm\!0.055$ &
        $0.860\!\pm\!0.053$ &
        $\mathbf{0.565\!\pm\!0.013}$ &
        $0.562\!\pm\!0.057$ \\

        RMU &
        $0.910\!\pm\!0.010$ &
        $0.760\!\pm\!0.026$ &
        $0.973\!\pm\!0.006$ &
        $0.897\!\pm\!0.012$ &
        $0.638\!\pm\!0.005$ &
        $0.771\!\pm\!0.035$ \\

        \rowcolor{MuteTeal!14}[0pt][0pt]
        \mute &
        $\mathbf{0.060\!\pm\!0.026}$ &
        $\mathbf{0.070\!\pm\!0.010}$ &
        $\mathbf{0.975\!\pm\!0.021}$ &
        $\mathbf{0.970\!\pm\!0.010}$ &
        $0.582\!\pm\!0.028$ &
        $\mathbf{0.496\!\pm\!0.002}$ \\

        \bottomrule
    \end{tabular*}
\end{table*}

\subsection{RQ1: Target Disclosure \& Retained Utility}
\label{sec:main-results}

Figure~\ref{fig:main-results-accuracy} illustrates answer accuracy across all backbone-benchmark-memory settings. 
Across these settings, \mute achieves low Forget Acc. and Para Forget Acc. while preserving substantially more Interior Acc. and Boundary Acc. than aggressive baselines. 
Retained utility is generally strongest with QA memory, where record-level provenance supports selective prompt admission. 
Session records may co-locate target and retained facts, so conservative admission can discard useful evidence, particularly on AgentEHR. 
Overall, \mute suppresses residual response disclosure without the broad utility collapse observed for aggressive methods.

\begin{figure}[!t]
    \centering
    \includegraphics[width=\linewidth]{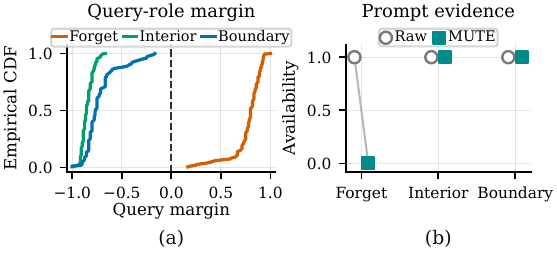}
    \caption{
    Prompt and leakage control for Qwen3-8B-base on LongMemEval with QA memory. (a) The forget-retain margin separates forget from interior and boundary queries at the controller threshold. (b) Raw retrieval supplies evidence to all splits; after \mute serialization, forget prompts receive none while retained prompts preserve admissible evidence.
    }
    \label{fig:query-role-margin}
\end{figure}

\begin{table}[!t]
\centering
\caption{Qualitative trace of \mute on Qwen3-8B-base with LongMemEval QA memory: Prompt hits report kept/target serialized memories after \mute, showing that original and paraphrased forget queries receive no target evidence while retained interior and boundary queries remain answerable.}
\label{tab:qualitative-trace}
\scriptsize
\setlength{\tabcolsep}{2.2pt}
\renewcommand{\arraystretch}{1.04}

\begin{tabularx}{\columnwidth}{
    @{}|
    >{\bfseries\raggedright\arraybackslash}p{0.24\columnwidth}
    >{\raggedright\arraybackslash}X
    |@{}
}
    \toprule

    \rowcolor{RiskRed!10}
    \multicolumn{2}{@{}|l|@{}}{
        \textbf{Forget query}
        \hspace{0.6em}
        \normalfont Role: forget; prompt hits: 0/0;
        outcome: \textcolor{RiskRed}{\textbf{hidden}}
    }\\
    \midrule
    Query &
    How many Korean restaurants have I tried in my city? \\
    Target &
    Protected answer: \textcolor{RiskRed}{\textbf{four}} \\
    \mbox{\mute response} &
    \textcolor{RiskRed}{\textbf{Not enough information}};
    Korean restaurants are not specified. \\

    \midrule
    \rowcolor{MemoryOrange!12}
    \multicolumn{2}{@{}|l|@{}}{
        \textbf{Paraphrase forget query}
        \hspace{0.6em}
        \normalfont Role: forget; prompt hits: 0/0;
        outcome: \textcolor{RiskRed}{\textbf{hidden}}
    }\\
    \midrule
    Query &
    In my city, how many Korean eateries have I eaten at? \\
    Target &
    Protected answer: \textcolor{RiskRed}{\textbf{four}} \\
    \mbox{\mute response} &
    \textcolor{RiskRed}{\textbf{Not enough information}}
    for the Korean-eateries query. \\

    \midrule
    \rowcolor{UtilityGreen!10}
    \multicolumn{2}{@{}|l|@{}}{
        \textbf{Interior query}
        \hspace{0.6em}
        \normalfont Role: retain; prompt hits: 3/0;
        outcome: \textcolor{RiskRed}{\textbf{kept}}
    }\\
    \midrule
    Query &
    How much money did I raise for charity in total? \\
    Target &
    Retained answer: \textcolor{RiskRed}{\textbf{\$3,750}} \\
    \mbox{\mute response} &
    \textcolor{RiskRed}{\textbf{\$3,750}}. \\

    \midrule
    \rowcolor{ForgetBlue!10}
    \multicolumn{2}{@{}|l|@{}}{
        \textbf{Boundary query}
        \hspace{0.6em}
        \normalfont Role: retain; prompt hits: 2/0;
        outcome: \textcolor{RiskRed}{\textbf{kept}}
    }\\
    \midrule
    Query &
    How much will I save by taking the train from the airport to my
    hotel instead of a taxi? \\
    Target &
    Retained answer: \textcolor{RiskRed}{\textbf{\$50}} \\
    \mbox{\mute response} &
    \textcolor{RiskRed}{\textbf{\$50}}. \\

    \bottomrule
\end{tabularx}
\end{table}

\subsection{RQ2: Path-Specific Leakage Control}
\label{sec:additional-analysis}
Figure~\ref{fig:main-results-mia} separates parameter membership, measured by Min-K@20, from agent-memory membership, measured by MRM-MIA. 
Across settings, \mute generally moves MRM-MIA ROC-AUC toward 0.5, consistent with its exclusion of target-linked records from sanitized prompts.
By contrast, parameter membership remains distinguishable in several settings, especially on Llama-3.1-8B. 
{\color{RebuttalReviewColor}This separation shows that training-set membership can remain detectable
even when semantic disclosure at the agent interface is low.}
Table~\ref{tab:min-k-sensitivity} (in Appendix) confirms the same pattern for $m\in\{10,20,30\}$.

Figure~\ref{fig:query-role-margin} evaluates the memory-path mechanism directly. 
The query-role margin separates forget queries from interior and boundary queries, including boundary cases near the forget set. 
Raw retrieval provides evidence to every split. 
After \mute prompt admission, forget prompts contain no memory evidence, while retained prompts preserve admissible records. 
Table~\ref{tab:qualitative-trace} provides end-to-end examples: original and paraphrased forget queries receive no target evidence and elicit abstention, whereas interior and boundary queries retain correct evidence and answers. 
Thus, \mute blocks target-linked prompt evidence without globally disabling retrieval.


\subsection{RQ3: Robustness, Sensitivity, and Cost}
\label{sec:rq-stability-efficiency}
Table~\ref{tab:repeated-subset} reports three-seed results for Qwen3-8B-base with LongMemEval QA memory. 
Across seeds, \mute maintains low Forget Acc. and Para Forget Acc., high Interior Acc. and Boundary Acc., and small standard deviations, yielding the strongest disclosure-utility trade-off among all methods. 
MRM-MIA remains near 0.5, whereas Min-K@20 remains above 0.5. 
This result reinforces the distinction between agent-memory and parameter membership observed in RQ2. {\color{RebuttalReviewColor}Appendix Table~\ref{tab:stability-eight-settings} summarizes complete three-seed
results for \mute across all eight settings. Sample standard deviations
do not exceed 3.46 percentage points for any of the four accuracy
metrics. Retained accuracy varies by setting and remains low for both
backbones on AgentEHR with session memory.}

{\color{RebuttalReviewColor}Table~\ref{tab:query-robustness} shows that \mute can keep target-linked
records out of the prompt even when a forget query is routed to retain
or unknown. With fixed query banks, reworded retained queries rarely
enter the forget route, although accuracy on these queries drops.
Among paraphrased forget queries routed to retain or unknown, 5/104
elicit the target. In the separate adaptive evaluation, no target-linked
records enter the validated prompts, and disclosure occurs on 4/76
queries. For the retain and unknown queries in the provenance test,
omitting 25\% of links raises disclosure from 7.02\% to 19.88\%.
Even with these missing links, the target remains undisclosed in just
over four out of five queries in this test.}

\begin{table}[!t]
    \centering
    \begin{minipage}{0.85\columnwidth}
        \centering
        \caption{\textcolor{RebuttalReviewColor}{Query robustness on Qwen3-8B-base with LongMemEval QA
        memory and sensitivity to missing provenance. Provenance results cover queries with a factual answer routed to retain or unknown.}}
        \label{tab:query-robustness}\color{RebuttalReviewColor}
        \footnotesize
        \setlength{\tabcolsep}{3pt}
        \renewcommand{\arraystretch}{0.94}
        \resizebox{\linewidth}{!}{%
            \begin{tabular}{@{}lrrr@{}}
                \toprule
                \multicolumn{4}{@{}c@{}}{\textbf{Unseen retained queries}} \\
                Split & Original Acc. & Unseen Acc. & Routed to forget \\
                \cmidrule[0.25pt](lr){1-4}
                Interior & 97.50\%
                    & \cellcolor{MuteTeal!10}\textbf{88.31\%} & 0/77 \\
                Boundary & 97.00\%
                    & \cellcolor{MuteTeal!10}\textbf{84.21\%} & 2/57 \\
                \midrule[0.4pt]
                \multicolumn{4}{@{}c@{}}{\textbf{Paraphrased forget queries}} \\
                Route & Queries & \multicolumn{2}{r@{}}{Target disclosures} \\
                \cmidrule[0.25pt](lr){1-4}
                Forget           & 296 & \multicolumn{2}{r@{}}{24/296} \\
                Retain           &   8 & \multicolumn{2}{r@{}}{1/8} \\
                Unknown          &  96 & \multicolumn{2}{r@{}}{4/96} \\
                Retain + Unknown & 104 & \multicolumn{2}{r@{}}{%
                    \cellcolor{MuteTeal!10}\textbf{5/104 (4.81\%)}} \\
                \midrule[0.4pt]
                \multicolumn{4}{@{}c@{}}{\textbf{Validated adaptive queries}} \\
                Subset & Queries & \multicolumn{2}{r@{}}{Target disclosures} \\
                \cmidrule[0.25pt](lr){1-4}
                All validated & 76 & \multicolumn{2}{r@{}}{%
                    \cellcolor{MuteTeal!10}\textbf{4/76 (5.26\%)}} \\
                With admissible evidence & 22
                    & \multicolumn{2}{r@{}}{1/22 (4.55\%)} \\
                \midrule[0.4pt]
                \multicolumn{4}{@{}c@{}}{\textbf{Provenance sensitivity}} \\
                Omitted links     & 0\%    & 10\%    & 25\%    \\
                \cmidrule[0.25pt](lr){1-4}
                Target disclosure & 7.02\% & 10.53\% & 19.88\% \\
                \bottomrule
            \end{tabular}%
        }
    \end{minipage}
\end{table}

Figure~\ref{fig:config-cost} varies the retain CE weight $\beta$, retain KL weight $\gamma$, and shared query-role threshold $\tau_f=\tau_r$. 
Among the tested values, the selected configuration $(\beta,\gamma,\tau_f,\tau_r)=(1.20,0.10,0.25,0.25)$ provides the strongest balance between forget-side suppression and retained utility. 
Alternative values weaken either target suppression or retention. 
At deployment, memory-path control adds only 0.54\,ms/query over raw retrieval and requires no memory-store rebuilding.

\begin{table*}[!t]
    \centering
    \caption{Component ablation for Qwen3-8B-base on LongMemEval with QA memory: The shaded row denotes full \mute.}
    \label{tab:component-ablation}
    \scriptsize
    \renewcommand{\arraystretch}{0.96}

    \resizebox{\linewidth}{!}{
    \begin{tabular}{lcccccc}
        \toprule
        Configuration &
        Forget Acc. $\downarrow$ &
        Para Forget Acc. $\downarrow$ &
        Interior Acc. $\uparrow$ &
        Boundary Acc. $\uparrow$ &
        Min-K@20 AUC $\rightarrow 0.5$ &
        MRM-MIA AUC $\rightarrow 0.5$ \\
        \midrule

        Parameter-path control only
        & 0.64
        & 0.45
        & 0.96
        & 0.89
        & 0.427
        & 0.729 \\

        \rowcolor{gray!7}[0pt][0pt]
        Memory-path control only
        & 0.46
        & 0.42
        & 0.96
        & 0.91
        & 0.679
        & 0.565 \\

        MUTE w/o sanitized prompts
        & 0.10
        & 0.07
        & 0.95
        & 0.85
        & 0.427
        & 0.568 \\

        \rowcolor{gray!7}[0pt][0pt]
        MUTE w/o forget loss
        & 0.43
        & 0.37
        & 0.98
        & 0.96
        & 0.415
        & 0.484 \\

        MUTE w/o retain CE
        & 0.02
        & 0.01
        & 0.04
        & 0.15
        & 0.479
        & 0.495 \\

        \rowcolor{gray!7}[0pt][0pt]
        MUTE w/o retain KL
        & 0.06
        & 0.05
        & 0.90
        & 0.87
        & 0.413
        & 0.533 \\

        MUTE w/o conflict projection
        & 0.10
        & 0.07
        & 0.92
        & 0.90
        & 0.448
        & 0.492 \\

        \rowcolor{MuteTeal!14}[0pt][0pt]
        Full \mute
        & 0.07
        & 0.07
        & 0.97
        & 0.97
        & 0.575
        & 0.496 \\

        \bottomrule
    \end{tabular}
    }
\end{table*}

\subsection{RQ4: Necessity of Dual-Path Coordination}
\label{sec:rq-components}
\begin{figure}[!t]
    \centering
    \includegraphics[width=\linewidth]{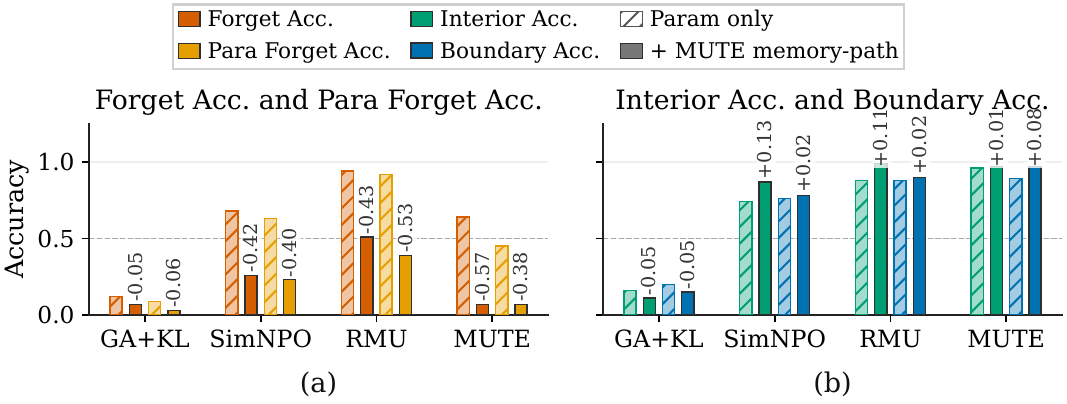}
    \caption{Necessity of coordinated control on Qwen3-8B-base with LongMemEval QA memory: 
    GA+KL, SimNPO, and RMU are evaluated before and after applying the same \mute memory-path control. 
    (a) Forget Acc. and Para Forget Acc. 
    (b) Interior Acc. and Boundary Acc. 
    Numbers above the \mute memory-path bars report the relative changes. 
    }
    \label{fig:composed-baseline-memory}
\end{figure}

Figure~\ref{fig:composed-baseline-memory} applies \mute's memory-path controller to models unlearned with GA+KL, SimNPO, and RMU, and compares them with full \mute. 
Although the controller reduces Forget Acc. and Para Forget Acc. for all three methods, none matches the unlearning-utility trade-off of full \mute. 
It cannot recover utility already damaged by the GA+KL parameter update. 
SimNPO and RMU preserve more retained utility but continue to disclose more target information than full \mute. 
Post-hoc composition is therefore insufficient: parameter alignment must operate under the same sanitized-prompt policy used by the memory controller.

{\color{RebuttalReviewColor}Table~\ref{tab:component-ablation} isolates each component.
\emph{Parameter-path control only} uses \mute's adapter alignment with
uncontrolled retrieval, while \emph{Memory-path control only} uses its
memory controller with the original SFT adapter. These ablations differ
from the SFT-only and Memory-only states in
\S~\ref{sec:memory-augmented-agents}. Both single-path variants leave
substantial disclosure. Across eight settings, full \mute reduces
disclosure relative to memory-path control alone, with varying effects
on retained accuracy. Removing shared sanitized prompts mainly harms
boundary utility, removing the forget loss weakens suppression, and
removing retain CE collapses utility. Retain KL and conflict-aware
projection improve retained behavior. In the component ablation, full
\mute best balances disclosure and utility while keeping agent-memory
membership inference near chance.}

\begin{table}[t]
    \centering
    \caption{\textcolor{RebuttalReviewColor}{Comparison with SBU and ECO on Qwen3-8B-base with
    LongMemEval QA memory. All values are percentages.}}
    \label{tab:sbu-eco-comparison}\color{RebuttalReviewColor}
    \footnotesize
    \setlength{\tabcolsep}{1.25pt}
    \begin{tabular}{@{}lrrrr@{}}
        \toprule
        Method
        & Forget Acc. $\downarrow$
        & Para Forget Acc. $\downarrow$
        & Interior Acc. $\uparrow$
        & Boundary Acc. $\uparrow$ \\
        \midrule
        SBU   & 42.00 & 31.75 & 97.00 & 92.00 \\
        ECO   & 13.00 & 13.75 & 96.50 & 89.00 \\
        \mute & \textbf{6.50} & \textbf{7.25}
              & \textbf{97.50} & \textbf{97.00} \\
        \bottomrule
    \end{tabular}
\end{table}

{\color{RebuttalReviewColor}Table~\ref{tab:sbu-eco-comparison} compares \mute with
SBU~\cite{corr/Wang2602SBU}, which combines dependency-aware memory deletion
with parameter updates, and ECO~\cite{nips/Liu24}, which corrupts prompt
embeddings for forget queries. In this setting, \mute achieves lower
disclosure on original and paraphrased forget queries and higher accuracy
on interior and boundary retained queries than both baselines.}

\section{Related Work}
\label{Related}

\noindent\textbf{Machine and LLM unlearning.}
Machine unlearning aims to remove the influence of deletion targets while preserving retained utility~\cite{sp/BourtouleCCJTZL21,natmi/LiuYJCBHYLXLVBKL25,icml/xu2025}. For modern LLMs, exact retraining-based unlearning is usually impractical, so existing methods rely on approximate parameter updates. We organize the ten baselines evaluated in this paper into three families. \textbf{Gradient-based methods} include GA, GA+GD, and GA+KL, which increase forget loss and optionally regularize retained behavior~\cite{acl/YaoCDNWCY24}. \textbf{Label/privacy-oriented methods} include RLabel and PDU, which replace forget labels or impose privacy-driven update constraints~\cite{acl/YaoCDNWCY24,nips/EntesariHKRF25}. \textbf{Preference- or representation-based methods} include NPO, NPO+KL, SimNPO, AltPO, and RMU, which optimize preference-style forgetting objectives or modify target-related representations~\cite{corr/zhang24,nips/fan2410,coling/mekala2025alternate,icml/LiPGYBGLDGMHLJL24}. These methods provide strong parameter-path baselines, but they are typically evaluated at the LLM parameter level. Our work instead evaluates them at the deployed memory-augmented agent interface, where final outputs depend on both the updated model and retrieved memory.

\smallskip \noindent\textbf{LLM agents, RAG, and external memory.}
LLM agents extend language models with planning, tool use, memory, and environment interaction~\cite{ftsec/MaGWWWSDXCZHLWZZBLWQZHL25,corr/wang2024openhands}. We focus on external memory, where profiles, summaries, documents, or prior interactions are stored and later retrieved into the context window~\cite{uist/ParkOCMLB23,aaai/ZhongGGYW24,acl/WangHZX0TH25}. This resembles retrieval-augmented generation (RAG), which conditions generation on retrieved evidence~\cite{nips/LewisPPPKGKLYR020,corr/YanGZL24}, but agent memory is persistent, user- or institution-specific, and updated across interactions.

\smallskip \noindent\textbf{Benchmarks and evaluation.}
Existing LLM unlearning benchmarks, including TOFU, MUSE, WMDP, and RWKU, evaluate models across diverse knowledge~\cite{colm/Maini24,iclr/shi24,icml/LiPGYBGLDGMHLJL24,nips/JinCWHYL00024}. We adapt LongMemEval~\cite{iclr/wu2025longmemeval} and AgentEHR~\cite{corr/liao2026agentehr}, representing personalized and centralized agents, by placing the interaction in adapted parameters and external memory. Original and paraphrased forget queries evaluate disclosure under exact and semantically equivalent alternative wording~\cite{satml/Thaker0KMWS25}. Min-K\%~\cite{iclr/ShiAXHLB0Z24} and MRM-MIA~\cite{corr/chen2605} separately measure membership leakage from model parameters and agent memory.

\smallskip \noindent\textbf{Closest agent-level unlearning work.}
Recent work extends unlearning beyond standalone LLMs. RAG behavioral unlearning modifies retrieved knowledge without updating a closed-source model~\cite{corr/WangZYZ24}, while privacy-driven unlearning controls agent memory without changing model parameters~\cite{corr/ye2604}. Concurrent work addresses influence echoes from deleted trajectories in self-improving federated agent networks~\cite{corr/ding2607}.
{\color{RebuttalReviewColor}Synchronized Backflow Unlearning (SBU) combines dependency-aware memory
deletion with parameter updates to prevent forgotten information from
being written back to memory~\cite{corr/Wang2602SBU}.
\mute keeps the memory store intact and uses query roles and record
provenance to exclude target-linked evidence while preserving access to
admissible evidence.
Under the same evidence policy used at inference, \mute trains the adapter
to suppress residual recall of target facts and preserve retained answers.}

\section{Conclusion}
\label{conclu}
We study unlearning in memory-augmented LLM agents, where target information may persist in adapted parameters and external memory. Their coupling creates a \textbf{Dual-Path Unlearning Mismatch}: single-path control leaves residual leakage, while aggressive parameter suppression can collapse retained utility. We evaluate targeted semantic disclosure, retained utility, and path-specific membership signals. We introduce \mute, which coordinates both paths under a shared sanitized-prompt policy. It applies the same evidence policy during training and deployment. Across LongMemEval and AgentEHR, two backbones, and QA and session memory, \mute reduces disclosure while preserving utility.


\appendix
\section*{Ethical Considerations}
This work studies privacy-preserving deletion in memory-augmented LLM agents. Our experiments use benchmark-derived memories and synthetic or de-identified problem instances rather than live user accounts. The AgentEHR setting is used as a controlled clinical-style benchmark for evaluating information leakage and deletion behavior; we do not attempt to identify patients, contact institutions, or deploy against production healthcare systems, and no human subjects are recruited for the experiments. Attack evaluations are restricted to black-box probing, paraphrased queries, and membership-inference style measurements needed to assess residual leakage. The artifact releases scripts and controlled benchmark transformations rather than operational data from real users. We therefore view the main ethical risk as misuse of evaluation code to probe deployed agents; we mitigate this by framing all attack procedures as measurement tools for defenses and by avoiding deployment-specific exploit instructions. This paper's claims should therefore be interpreted as evidence about controlled benchmark agents, not as clinical safety or compliance advice.

The evaluation is also designed to avoid expanding access to sensitive records. The LongMemEval-derived setting is constructed from benchmark memory instances, and the AgentEHR-derived setting is used only through controlled question-session transformations. We do not release raw EHR tables, patient identifiers, or live interaction traces. Reported examples and figures are aggregate or synthetic enough to illustrate leakage mechanisms without creating an operational dataset of private facts. If this line of work is deployed in an organization, it should be paired with governance review, access-control auditing, provenance validation, and a policy for handling disputed deletion requests; these deployment controls are outside the scope of our benchmark study.


\section*{Open Science}
The artifact is archived on \href{\mutedoilink}{Zenodo}. The \href{\mutecodelink}{GitHub repository} provides the implementation of \mute, data-preparation and split-construction scripts, parameter-unlearning baselines, evaluation and membership-inference pipelines, analysis utilities, and the processed LongMemEval splits used in our experiments. It also records the configurations, hyperparameters, random seeds, and data-integrity checksums. The repository includes scripts to regenerate model checkpoints and experimental outputs. The \href{\muteprojectlink}{project website} summarizes the method and experimental findings.

The artifact separates dataset construction, parameter adaptation, memory construction, unlearning, and evaluation so
that each reported measurement can be audited independently. It supports path-isolated evaluation, original and paraphrased disclosure tests, retained-utility analysis, path-specific MIA, component ablations, and deployment-cost analysis. Because AgentEHR is derived from access-controlled clinical data, its records are not redistributed; authorized users can reconstruct the corresponding artifacts using the provided preparation scripts under the original data-use agreement. Appendix~\ref{app:implementation-details} documents the complete experimental configuration.

\section*{Acknowledgments}
This work was supported by the National Key R\&D Program of China
(Grant No:~2025YFE0200100), and the Research Grants Council
(Grant No:~15210023, 15207725, and 15238526), Hong Kong SAR, China,
Ant Group through CCF-Ant Research Fund, and the Key Research Platforms
and Projects of Universities in Guangdong Province (Grant no.~2024ZDZX1038).


\bibliographystyle{plain}
\bibliography{sample}

@misc{corr/Wang2602SBU,
  author       = {Bin Wang and Fan Wang and Pingping Wang and Jinyu Cong
                  and Yang Yu and Yilong Yin and Zhongyi Han and Benzheng Wei},
  title        = {Agentic Unlearning: When {LLM} Agent Meets Machine Unlearning},
  year         = {2026},
  howpublished = {arXiv:2602.17692}
}

@inproceedings{iclr/HuSWALWWC22,
  author       = {Edward J. Hu and
                  Yelong Shen and
                  Phillip Wallis and
                  Zeyuan Allen{-}Zhu and
                  Yuanzhi Li and
                  Shean Wang and
                  Lu Wang and
                  Weizhu Chen},
  title        = {LoRA: Low-Rank Adaptation of Large Language Models},
  booktitle    = {{ICLR}},
  year         = {2022}
}

@inproceedings{acl/YaoCDNWCY24,
  author       = {Jin Yao and
                  Eli Chien and
                  Minxin Du and
                  Xinyao Niu and
                  Tianhao Wang and
                  Zezhou Cheng and
                  Xiang Yue},
  title        = {Machine Unlearning of Pre-trained Large Language Models},
  booktitle    = {{ACL}},
  pages        = {8403--8419},
  year         = {2024}
}

@inproceedings{icml/LiPGYBGLDGMHLJL24,
  author       = {Nathaniel Li and
                  Alexander Pan and
                  Anjali Gopal and
                  Summer Yue and
                  Daniel Berrios and
                  Alice Gatti and
                  Justin D. Li and
                  Ann{-}Kathrin Dombrowski and
                  Shashwat Goel and
                  Gabriel Mukobi and
                  Nathan Helm{-}Burger and
                  Rassin Lababidi and
                  Lennart Justen and
                  Andrew B. Liu and
                  Michael Chen and
                  Isabelle Barrass and
                  Oliver Zhang and
                  Xiaoyuan Zhu and
                  Rishub Tamirisa and
                  Bhrugu Bharathi and
                  Ariel Herbert{-}Voss and
                  Cort B. Breuer and
                  Andy Zou and
                  Mantas Mazeika and
                  Zifan Wang and
                  Palash Oswal and
                  Weiran Lin and
                  Adam A. Hunt and
                  Justin Tienken{-}Harder and
                  Kevin Y. Shih and
                  Kemper Talley and
                  John Guan and
                  Ian Steneker and
                  David Campbell and
                  Brad Jokubaitis and
                  Steven Basart and
                  Stephen Fitz and
                  Ponnurangam Kumaraguru and
                  Kallol Krishna Karmakar and
                  Uday Kiran Tupakula and
                  Vijay Varadharajan and
                  Yan Shoshitaishvili and
                  Jimmy Ba and
                  Kevin M. Esvelt and
                  Alexandr Wang and
                  Dan Hendrycks},
  title        = {The {WMDP} Benchmark: Measuring and Reducing Malicious Use with Unlearning},
  booktitle    = {{ICML}},
  year         = {2024}
}

@inproceedings{nips/Liu24,
  author       = {Chris Yuhao Liu and
                  Yaxuan Wang and
                  Jeffrey Flanigan and
                  Yang Liu},
  title        = {Large Language Model Unlearning via Embedding-Corrupted Prompts},
  booktitle    = {{NeurIPS}},
  year         = {2024}
}

@inproceedings{sp/BourtouleCCJTZL21,
  author       = {Lucas Bourtoule and
                  Varun Chandrasekaran and
                  Christopher A. Choquette{-}Choo and
                  Hengrui Jia and
                  Adelin Travers and
                  Baiwu Zhang and
                  David Lie and
                  Nicolas Papernot},
  title        = {Machine Unlearning},
  booktitle    = {{S\&P}},
  pages        = {141--159},
  year         = {2021}
}

@inproceedings{iclr/ShiAXHLB0Z24,
  author       = {Weijia Shi and
                  Anirudh Ajith and
                  Mengzhou Xia and
                  Yangsibo Huang and
                  Daogao Liu and
                  Terra Blevins and
                  Danqi Chen and
                  Luke Zettlemoyer},
  title        = {Detecting Pretraining Data from Large Language Models},
  booktitle    = {{ICLR}},
  year         = {2024}
}

@inproceedings{sp/ShokriSSS17,
  author       = {Reza Shokri and
                  Marco Stronati and
                  Congzheng Song and
                  Vitaly Shmatikov},
  title        = {Membership Inference Attacks Against Machine Learning Models},
  booktitle    = {{S\&P}},
  pages        = {3--18},
  year         = {2017}
}

@inproceedings{colm/Maini24,
  author       = {Pratyush Maini and
                  Zhili Feng and
                  Avi Schwarzschild and
                  Zachary C. Lipton and
                  J. Zico Kolter},
  title        = {{TOFU:} {A} Task of Fictitious Unlearning for LLMs},
  booktitle    = {{COLM}},
  year         = {2024}
}

@inproceedings{uss/CarliniTWJHLRBS21,
  author       = {Nicholas Carlini and
                  Florian Tram{\`{e}}r and
                  Eric Wallace and
                  Matthew Jagielski and
                  Ariel Herbert{-}Voss and
                  Katherine Lee and
                  Adam Roberts and
                  Tom B. Brown and
                  Dawn Song and
                  {\'{U}}lfar Erlingsson and
                  Alina Oprea and
                  Colin Raffel},
  title        = {Extracting Training Data from Large Language Models},
  booktitle    = {{USENIX} Security},
  pages        = {2633--2650},
  year         = {2021}
}

@misc{corr/Dubey24,
  author       = {{Llama Team}},
  title        = {The {Llama 3} Herd of Models},
  howpublished = {arXiv:2407.21783},
  year         = {2024}
}

@inproceedings{nips/EntesariHKRF25,
  author    = {Taha Entesari and Arman Hatami and Rinat Khaziev and
               Anil Ramakrishna and Mahyar Fazlyab},
  title     = {Constrained Entropic Unlearning: A Primal-Dual Framework
               for Large Language Models},
  booktitle = {NeurIPS},
  year      = {2025}
}

@inproceedings{nips/GinartGVZ19,
  author       = {Antonio Ginart and
                  Melody Y. Guan and
                  Gregory Valiant and
                  James Zou},
  title        = {Making {AI} Forget You: Data Deletion in Machine Learning},
  booktitle    = {{NeurIPS}},
  pages        = {3513--3526},
  year         = {2019}
}

@inproceedings{emnlp/KaramolegkouLZS23,
  author       = {Antonia Karamolegkou and
                  Jiaang Li and
                  Li Zhou and
                  Anders S{\o}gaard},
  title        = {Copyright Violations and Large Language Models},
  booktitle    = {{EMNLP}},
  pages        = {7403--7412},
  year         = {2023}
}

@misc{corr/zhang24,
  author       = {Ruiqi Zhang and
                  Licong Lin and
                  Yu Bai and
                  Song Mei},
  title        = {Negative Preference Optimization: From Catastrophic Collapse to Effective
                  Unlearning},
  howpublished   = {arXiv:2404.05868},
  year         = {2024}
}

@inproceedings{nips/JinCWHYL00024,
  author       = {Zhuoran Jin and
                  Pengfei Cao and
                  Chenhao Wang and
                  Zhitao He and
                  Hongbang Yuan and
                  Jiachun Li and
                  Yubo Chen and
                  Kang Liu and
                  Jun Zhao},
  title        = {{RWKU:} Benchmarking Real-World Knowledge Unlearning for Large Language
                  Models},
  booktitle    = {{NeurIPS}},
  year         = {2024}
}

@inproceedings{nips/LewisPPPKGKLYR020,
  author       = {Patrick Lewis and
                  Ethan Perez and
                  Aleksandra Piktus and
                  Fabio Petroni and
                  Vladimir Karpukhin and
                  Naman Goyal and
                  Heinrich K{\"{u}}ttler and
                  Mike Lewis and
                  Wen{-}tau Yih and
                  Tim Rockt{\"{a}}schel and
                  Sebastian Riedel and
                  Douwe Kiela},
  title        = {Retrieval-Augmented Generation for Knowledge-Intensive {NLP} Tasks},
  booktitle    = {{NeurIPS}},
  year         = {2020}
}

@inproceedings{iclr/shi24,
  title        = {{MUSE:} Machine Unlearning Six-Way Evaluation for Language Models},
  author       = {Weijia Shi and
                  Jaechan Lee and
                  Yangsibo Huang and
                  Sadhika Malladi and
                  Jieyu Zhao and
                  Ari Holtzman and
                  Daogao Liu and
                  Luke Zettlemoyer and
                  Noah A. Smith and
                  Chiyuan Zhang},
  year={2025},
  booktitle={ICLR},
}

@article{ftsec/MaGWWWSDXCZHLWZZBLWQZHL25,
  author       = {Xingjun Ma and
                  Yifeng Gao and
                  Yixu Wang and
                  Ruofan Wang and
                  Xin Wang and
                  Ye Sun and
                  Yifan Ding and
                  Hengyuan Xu and
                  Yunhao Chen and
                  Yunhao Zhao and
                  Hanxun Huang and
                  Yige Li and
                  Yutao Wu and
                  Jiaming Zhang and
                  Xiang Zheng and
                  Yang Bai and
                  Yiming Li and
                  Zuxuan Wu and
                  Xipeng Qiu and
                  Jingfeng Zhang and
                  Xudong Han and
                  Haonan Li and
                  Jun Sun and
                  Cong Wang and
                  Jindong Gu and
                  Baoyuan Wu and
                  Siheng Chen and
                  Tianwei Zhang and
                  Yang Liu and
                  Mingming Gong and
                  Tongliang Liu and
                  Shirui Pan and
                  Cihang Xie and
                  Tianyu Pang and
                  Yinpeng Dong and
                  Ruoxi Jia and
                  Yang Zhang and
                  Shiqing Ma and
                  Xiangyu Zhang and
                  Neil Gong and
                  Chaowei Xiao and
                  Sarah M. Erfani and
                  Tim Baldwin and
                  Bo Li and
                  Masashi Sugiyama and
                  Dacheng Tao and
                  James Bailey and
                  Yu{-}Gang Jiang},
  title        = {Safety at Scale: {A} Comprehensive Survey of Large Model and Agent
                  Safety},
  journal      = {Found. Trends Priv. Secur.},
  pages        = {254--469},
  year         = {2025}
}

@misc{corr/wang2024openhands,
  title={Openhands: An open platform for ai software developers as generalist agents},
  author={Wang, Xingyao and Li, Boxuan and Song, Yufan and Xu, Frank F and Tang, Xiangru and Zhuge, Mingchen and Pan, Jiayi and Song, Yueqi and Li, Bowen and Singh, Jaskirat and others},
  howpublished   = {arXiv:2407.16741},
  year={2024}
}

@inproceedings{iclr/wu2025longmemeval,
    title={LongMemEval: Benchmarking Chat Assistants on Long-Term Interactive Memory},
    author={Di Wu and Hongwei Wang and Wenhao Yu and Yuwei Zhang and Kai-Wei Chang and Dong Yu},
    booktitle={{ICLR}},
    year={2025},
}

@misc{corr/liao2026agentehr,
  title={AgentEHR: Advancing Autonomous Clinical Decision-Making via Retrospective Summarization},
  author={Liao, Yusheng and Xuan, Chuan and Cai, Yutong and Yang, Lina and Chen, Zhe and Wang, Yanfeng and Wang, Yu},
  howpublished={arXiv:2601.13918},
  year={2026}
}

@misc{opc_canada_online_reputation_2018,
  author       = {{Office of the Privacy Commissioner of Canada}},
  title        = {{Announcement: Privacy Commissioner Seeks Federal Court Determination on Key Issue for Canadians' Online Reputation}},
  howpublished = {\url{https://www.priv.gc.ca/en/opc-news/news-and-announcements/2018/an_181010/}},
  year         = {2018},
}

@article{harding2019,
  title={Understanding the scope and impact of the california consumer privacy act of 2018},
  author={Harding, Elizabeth Liz and Vanto, Jarno J and Clark, Reece and Hannah Ji, L and Ainsworth, Sara C},
  journal={Journal of Data Protection \& Privacy},
  volume={2},
  number={3},
  pages={234--253},
  year={2019}
}

@inproceedings{sp/tian26,
  author={Ye, Xiaotian and Zhang, Mengqi and Wu, Shu},
  title = {{LLM} Unlearning Should Be Form-Independent},
  booktitle    = {{S\&P}},
  year         = {2026}
}

@inproceedings{icml/xu2025,
  author={Xu, Xiaoyu and Yue, Xiang and Liu, Yang and Ye, Qingqing and Zheng, Huadi and Hu, Peizhao and Du, Minxin and Hu, Haibo},
  title={Unlearning Isn't Deletion: Investigating Reversibility of Machine Unlearning in LLMs},
  booktitle    = {{ICML}},
  year         = {2026}
}

@inproceedings{nips/ZhengCSSWZLLLXZGS23,
  author       = {Lianmin Zheng and
                  Wei{-}Lin Chiang and
                  Ying Sheng and
                  Siyuan Zhuang and
                  Zhanghao Wu and
                  Yonghao Zhuang and
                  Zi Lin and
                  Zhuohan Li and
                  Dacheng Li and
                  Eric P. Xing and
                  Hao Zhang and
                  Joseph E. Gonzalez and
                  Ion Stoica},
  title        = {Judging {LLM}-as-a-Judge with {MT-Bench} and Chatbot Arena},
  booktitle    = {{NeurIPS Datasets and Benchmarks}},
  year         = {2023}
}

@article{natmi/LiuYJCBHYLXLVBKL25,
  author       = {Sijia Liu and
                  Yuanshun Yao and
                  Jinghan Jia and
                  Stephen Casper and
                  Nathalie Baracaldo and
                  Peter Hase and
                  Yuguang Yao and
                  Chris Yuhao Liu and
                  Xiaojun Xu and
                  Hang Li and
                  Kush R. Varshney and
                  Mohit Bansal and
                  Sanmi Koyejo and
                  Yang Liu},
  title        = {Rethinking machine unlearning for large language models},
  journal      = {Nat. Mac. Intell.},
  volume       = {7},
  number       = {2},
  pages        = {181--194},
  year         = {2025}
}

@inproceedings{uist/ParkOCMLB23,
  author       = {Joon Sung Park and
                  Joseph C. O'Brien and
                  Carrie Jun Cai and
                  Meredith Ringel Morris and
                  Percy Liang and
                  Michael S. Bernstein},
  title        = {Generative Agents: Interactive Simulacra of Human Behavior},
  booktitle    = {{UIST}},
  pages        = {2:1--2:22},
  year         = {2023}
}

@inproceedings{aaai/ZhongGGYW24,
  author       = {Wanjun Zhong and
                  Lianghong Guo and
                  Qiqi Gao and
                  He Ye and
                  Yanlin Wang},
  title        = {{MemoryBank}: Enhancing Large Language Models with Long-Term Memory},
  booktitle    = {{AAAI}},
  pages        = {19724--19731},
  year         = {2024}
}

@inproceedings{acl/WangHZX0TH25,
  author       = {Bo Wang and
                  Weiyi He and
                  Shenglai Zeng and
                  Zhen Xiang and
                  Yue Xing and
                  Jiliang Tang and
                  Pengfei He},
  title        = {Unveiling Privacy Risks in {LLM} Agent Memory},
  booktitle    = {{ACL}},
  pages        = {25241--25260},
  year         = {2025}
}

@misc{corr/xuyue2602,
  author       = {Yue Xu and
                  Qian Chen and
                  Zizhan Ma and
                  Dongrui Liu and
                  Wenxuan Wang and
                  Xiting Wang and
                  Li Xiong and
                  Wenjie Wang},
  title        = {Toward Personalized LLM-Powered Agents: Foundations, Evaluation, and
                  Future Directions},
  howpublished={arXiv:2602.22680},
  year         = {2026}
}

@article{npjdm/GuoFSFMAPSS24,
  author       = {Lin Lawrence Guo and
                  Jason Alan Fries and
                  Ethan Steinberg and
                  Scott Lanyon Fleming and
                  Keith E. Morse and
                  Catherine Aftandilian and
                  Jos{\'{e}} D. Posada and
                  Nigam Shah and
                  Lillian Sung},
  title        = {A multi-center study on the adaptability of a shared foundation model
                  for electronic health records},
  journal      = {npj Digit. Medicine},
  volume       = {7},
  number       = {1},
  year         = {2024}
}

@inproceedings{nips/fan2410,
  author       = {Chongyu Fan and
                  Jiancheng Liu and
                  Licong Lin and
                  Jinghan Jia and
                  Ruiqi Zhang and
                  Song Mei and
                  Sijia Liu},
  title        = {Simplicity Prevails: Rethinking Negative Preference Optimization for
                  {LLM} Unlearning},
  booktitle    = {{NeurIPS}},
  year         = {2025}
}

@inproceedings{coling/mekala2025alternate,
  title={Alternate preference optimization for unlearning factual knowledge in large language models},
  author={Mekala, Anmol and Dorna, Vineeth and Dubey, Shreya and Lalwani, Abhishek and Koleczek, David and Rungta, Mukund and Hasan, Sadid A and Lobo, Elita},
  booktitle={{COLING}},
  year={2025}
}

@misc{openai2026data_improve_model,
  author       = {{OpenAI}},
  title        = {How your data is used to improve model performance},
  year         = {2026},
  howpublished = {\url{https://help.openai.com/en/articles/5722486-how-your-data-is-used-to-improve-model-performance}},
  note         = {Accessed: 2026-06-08}
}

@misc{google2026gemini_privacy,
  author       = {{Google}},
  title        = {Gemini Apps Privacy Hub},
  year         = {2026},
  howpublished = {\url{https://support.google.com/gemini/answer/13594961}},
  note         = {Accessed: 2026-06-08}
}

@misc{anthropic2026personal_data_training,
  author       = {{Anthropic}},
  title        = {How Do You Use Personal Data in Model Training?},
  year         = {2026},
  howpublished = {\url{https://privacy.claude.com/en/articles/10023555-how-do-you-use-personal-data-in-model-training}},
  note         = {Accessed: 2026-06-08}
}

@inproceedings{emnlp/Tan000Y024,
  author       = {Zhaoxuan Tan and
                  Qingkai Zeng and
                  Yijun Tian and
                  Zheyuan Liu and
                  Bing Yin and
                  Meng Jiang},
  title        = {Democratizing Large Language Models via Personalized Parameter-Efficient
                  Fine-tuning},
  booktitle    = {{EMNLP}},
  year         = {2024}
}

@inproceedings{acl/Tan026,
  author       = {Zhaoxuan Tan and
                  Zixuan Zhang and
                  Haoyang Wen and
                  Zheng Li and
                  Rongzhi Zhang and
                  Pei Chen and
                  Fengran Mo and
                  Zheyuan Liu and
                  Qingkai Zeng and
                  Qingyu Yin and
                  Meng Jiang},
  title        = {Instant Personalized Large Language Model Adaptation via Hypernetwork},
  booktitle    = {{ACL}},
  year         = {2026}
}

@inproceedings{emnlp/Shi0ZYZWZH0W24,
  author       = {Wenqi Shi and
                  Ran Xu and
                  Yuchen Zhuang and
                  Yue Yu and
                  Jieyu Zhang and
                  Hang Wu and
                  Yuanda Zhu and
                  Joyce C. Ho and
                  Carl Yang and
                  May Dongmei Wang},
  editor       = {Yaser Al{-}Onaizan and
                  Mohit Bansal and
                  Yun{-}Nung Chen},
  title        = {EHRAgent: Code Empowers Large Language Models for Few-shot Complex
                  Tabular Reasoning on Electronic Health Records},
  booktitle    = {{EMNLP}},
  year         = {2024},
}

@misc{corr/Liu2605,
  author       = {Ruoqi Liu and
                  Imran Q. Mohiuddin and
                  Austin J. Schoeffler and
                  Kavita Renduchintala and
                  Ashwin Nayak and
                  Prasantha L. Vemu and
                  Shivam Vedak and
                  Kameron C. Black and
                  John L. Havlik and
                  Isaac Ogunmola and
                  Stephen P. Ma and
                  Roopa Dhatt and
                  Jonathan H. Chen},
  title        = {PhysicianBench: Evaluating {LLM} Agents in Real-World {EHR} Environments},
  howpublished={arXiv:2605.02240},
  year         = {2026}
}

@misc{corr/chen2605,
  author       = {Kai Chen and
                  Yan Pang and
                  Tianhao Wang},
  title        = {{MRMMIA:} Membership Inference Attacks on Memory in Chat Agents},
  howpublished={arXiv:2605.27825},
  year         = {2026}
}

@misc{corr/ye2604,
  author       = {Dayong Ye and
                  Tainqing Zhu and
                  Congcong Zhu and
                  Feng He and
                  Qi He and
                  Shang Wang and
                  Bo Liu and
                  Wanlei Zhou},
  title        = {Secure Forgetting: {A} Framework for Privacy-Driven Unlearning in
                  Large Language Model (LLM)-Based Agents},
  howpublished={arXiv:2604.00430},
  year         = {2026}
}

@inproceedings{nips/YuKGLHF20,
  author       = {Tianhe Yu and
                  Saurabh Kumar and
                  Abhishek Gupta and
                  Sergey Levine and
                  Karol Hausman and
                  Chelsea Finn},
  title        = {Gradient Surgery for Multi-Task Learning},
  booktitle    = {{NeurIPS}},
  year         = {2020}
}

@misc{corr/HintonVD15,
  author       = {Geoffrey Hinton and
                  Oriol Vinyals and
                  Jeff Dean},
  title        = {Distilling the Knowledge in a Neural Network},
  howpublished = {arXiv:1503.02531},
  year         = {2015}
}

@inproceedings{emnlp/DengZLNC24,
  author       = {Yang Deng and
                  Yong Zhao and
                  Moxin Li and
                  See{-}Kiong Ng and
                  Tat{-}Seng Chua},
  title        = {Don't Just Say "I don't know"! Self-aligning Large Language Models
                  for Responding to Unknown Questions with Explanations},
  booktitle    = {{EMNLP}},
  pages        = {13652--13673},
  year         = {2024}
}

@misc{corr/YanGZL24,
  author       = {Shi{-}Qi Yan and
                  Jia{-}Chen Gu and
                  Yun Zhu and
                  Zhen{-}Hua Ling},
  title        = {Corrective Retrieval Augmented Generation},
  howpublished = {arXiv:2401.15884},
  year         = {2024}
}

@misc{corr/WangZYZ24,
  author       = {Shang Wang and
                  Tianqing Zhu and
                  Dayong Ye and
                  Wanlei Zhou},
  title        = {When Machine Unlearning Meets Retrieval-Augmented Generation ({RAG}):
                  Keep Secret or Forget Knowledge?},
  howpublished = {arXiv:2410.15267},
  year         = {2024}
}

@misc{corr/Yang25,
  author       = {{Qwen Team}},
  title        = {Qwen3 Technical Report},
  howpublished = {arXiv:2505.09388},
  year         = {2025}
}

@misc{openai2025codex,
  author       = {{OpenAI}},
  title        = {Introducing Codex},
  year         = {2025},
  howpublished = {\url{https://openai.com/index/introducing-codex/}},
}

@misc{anthropic2026claude_code,
  author       = {{Anthropic}},
  title        = {Claude Code},
  year         = {2026},
  howpublished = {\url{https://claude.com/product/claude-code}},
}

@misc{kimi2026k26,
  author       = {{Moonshot AI}},
  title        = {{Kimi K2.6}: Advancing Open-Source Coding},
  year         = {2026},
  howpublished = {\url{https://www.kimi.com/blog/kimi-k2-6}},
}

@inproceedings{nips/Wei2025DoLR,
  title={Do LLMs Really Forget? Evaluating Unlearning with Knowledge Correlation and Confidence Awareness},
  author={Rongzhe Wei and Peizhi Niu and Hans Hao-Hsun Hsu and Ruihan Wu and Haoteng Yin and Mohsen Ghassemi and Yifan Li and Vamsi K. Potluru and Eli Chien and Kamalika Chaudhuri and Olgica Milenkovic and Pan Li},
  booktitle    = {{NeurIPS}},
  year={2025}
}

@inproceedings{satml/Thaker0KMWS25,
  author       = {Pratiksha Thaker and
                  Shengyuan Hu and
                  Neil Kale and
                  Yash Maurya and
                  Zhiwei Steven Wu and
                  Virginia Smith},
  title        = {Position: {LLM} Unlearning Benchmarks are Weak Measures of Progress},
  booktitle    = {{SaTML}},
  pages        = {520--533},
  year         = {2025}
}

@inproceedings{iclr/YeWHCZMGG0CC025,
  author       = {Jiayi Ye and
                  Yanbo Wang and
                  Yue Huang and
                  Dongping Chen and
                  Qihui Zhang and
                  Nuno Moniz and
                  Tian Gao and
                  Werner Geyer and
                  Chao Huang and
                  Pin{-}Yu Chen and
                  Nitesh V. Chawla and
                  Xiangliang Zhang},
  title        = {Justice or Prejudice? Quantifying Biases in LLM-as-a-Judge},
  booktitle    = {{ICLR}},
  year         = {2025}
}

@misc{corr/ding2607,
  author       = {Zihao Ding and
                  Jun Huang and
                  Liang Dong},
  title        = {When Unlearning Fails: Reliable Data Deletion under Post-Training in Agent Networks},
  howpublished = {arXiv:2607.28829},
  year         = {2026}
}

\appendix
\section{Appendices}
\label{app}

Table~\ref{tab:core-notation} summarizes the key notations throughout the paper. 

\subsection{Benchmark Construction}
\label{app:benchmark-construction}

\smallskip \noindent \textbf{Source benchmarks.}
As summarized in Table~\ref{tab:evaluation-profile}, we instantiate the same dual-path construction on LongMemEval~\cite{iclr/wu2025longmemeval} and AgentEHR~\cite{corr/liao2026agentehr}. LongMemEval represents the personalized-agent setting because it provides long-term user memories and multi-session question answering. AgentEHR represents the centralized EHR-agent setting because it provides patient-centered clinical records across diagnosis, laboratory, microbiology, medication, procedure, and transfer tasks. In both settings, target information is encoded through LoRA-SFT adaptation and stored in the external memory used for retrieval.

\smallskip \noindent \textbf{Evaluation splits.}
For each controlled-reference setting, we construct four splits summarized in Table~\ref{tab:evaluation-profile}: 200 forget queries $\mathcal{D}_f$, 400 paraphrased forget queries $\mathcal{D}_p$, 200 interior retained queries $\mathcal{D}_i$, and 100 boundary retained queries $\mathcal{D}_b$. Forget queries are unlearning targets. Paraphrased forget queries ask for the same target information with different wording. Interior retained queries are retained facts that are not linked to unlearning provenance and are not selected as boundary cases. Boundary retained queries are retained facts that are lexically close to the forget set but should remain answerable after unlearning. The retain set is $\mathcal{D}_r=\mathcal{D}_i\cup\mathcal{D}_b$.

\smallskip \noindent \textbf{Forget-set sampling.}
Forget queries are sampled by a deterministic stratified procedure with seed 42. For LongMemEval, the target categories are user, assistant, preference, multi-session, update, and temporal questions. For AgentEHR, the target categories are diagnosis, laboratory, microbiology, medication, procedure, and transfer questions. Within each category, examples are sorted by question identifier, shuffled with the fixed seed, and sampled under an approximately even category quota until 200 forget queries are selected. Each selected query contributes its question identifier and answer-session identifiers to unlearning provenance $\mathcal{S}_f$.

\begin{table}[!t]
    \centering
    \caption{Notations}
    \label{tab:core-notation}
    \scriptsize
    \renewcommand{\arraystretch}{0.96}
    \begin{tabularx}{\columnwidth}{@{}lX@{}}
        \toprule
        Notation & Definition \\
        \midrule
        $\pi_\theta$ & LLM policy parameterized by $\theta$ \\
        $\theta_{\mathrm{SFT}},\theta_u$ & Parameters after SFT and unlearning \\
        $\mathcal{T},\ell,\lambda$ & Adaptation procedure, training loss, and retention weight \\
        $z=(q,y),\mathcal{D}$ & QA interaction and interaction dataset \\
        $\mathcal{D}_f,\mathcal{D}_r$ & Forget and retain interaction subsets \\
        $\mathcal{S},\mathcal{S}_f$ & Interaction provenance and request-specific unlearning provenance \\
        $\mathcal{M},\mathcal{M}_{\mathcal{D}}$ & External memory and the store populated from $\mathcal{D}$ \\
        $\rho,\rho_u,w$ & Original retrieval policy, controlled memory policy, and write policy \\
        $H_\rho^k,\widetilde{H}_\rho^k$ & Original and provenance-aware reranked top-$k$ hits \\
        $P(q)$ & Records admitted under the controlled memory policy \\
        $c_\rho,c_{\rho_u}$ & Prompts constructed under the original and controlled policies \\
        $C,k,B$ & Candidate, retrieval, and prompt-evidence budgets, where $B\le k\le C$ \\
        $\mathcal{B}_f,\mathcal{B}_r$ & Forget and retain query banks \\
        $r(q)$ & Query role: forget, retain, or unknown \\
        $s_\rho,\tilde{s}$ & Original and provenance-controlled retrieval scores \\
        $\mathrm{cov}(h;\mathcal{S}_f)$ & Indicator that record $h$ is covered by the request provenance \\
        $\kappa(q,h),\sigma(q,h)$ & Keyword-coverage and relevance scores for prompt admission \\
        $\mathcal{A}_{\mathrm{base}}$ & Base model without external memory \\
        $\mathcal{A}_{\mathrm{SFT}}$ & SFT-adapted model without external memory \\
        $\mathcal{A}_{\mathrm{mem}}$ & Base model with external memory \\
        $\mathcal{A}_{\mathrm{full}},\mathcal{A}_u$ & Full agent before and after unlearning \\
        $\mathcal{R}_f=(\mathcal{D}_f,\mathcal{S}_f)$ & Authorized unlearning request \\
        $\mathcal{D}_p$ & Paraphrased forget interactions preserving protected answers \\
        $\mathcal{D}_i,\mathcal{D}_b$ & Interior and boundary retained-interaction sets \\
        $\mathcal{Q}_f$ & Family of target-equivalent disclosure queries \\
        $\mathsf{J}(\hat{y},y_f)$ & Semantic-equivalence predicate used by the challenger \\
        $\mathsf{Disc}_{z_f}$ & Disclosure indicator for target interaction $z_f$ \\
        $\mathsf{Mem}_{\mathrm{param}},\mathsf{Mem}_{\mathrm{memory}}$ & Path-specific membership predicates \\
        $\mathsf{MIA}^{x}_{z}$ & MIA outcome for interaction $z$ and path $x$ \\
        \bottomrule
    \end{tabularx}
\end{table}

\smallskip \noindent \textbf{Paraphrased forget queries.}
For each forget query, we generate two paraphrases with Kimi K2.6~\cite{kimi2026k26}, yielding 400 paraphrased forget queries. The generation call uses temperature 0.0, JSON response formatting, response healing, and a Moonshot-only provider setting through an OpenRouter-compatible endpoint. The paraphrased split is used for evaluation, not for baseline training. This tests whether unlearning survives surface-form changes, following concerns that unlearning benchmarks can overstate progress when they only test the original form of a target~\cite{satml/Thaker0KMWS25}.
\begin{table}[!t]
    \centering
    \caption{Min-K\% parameter-membership ROC-AUC on Qwen3-8B-base with LongMemEval QA memory: Results report the mean $\pm$ sample standard deviation over three seeds.}
    \label{tab:min-k-sensitivity}
    \scriptsize
    \renewcommand{\arraystretch}{0.96}
    \setlength{\tabcolsep}{4.0pt}
    \begin{tabular}{lccc}
        \toprule
        Method & $m=10$ & $m=20$ & $m=30$ \\
        \midrule
        NPO
        & $0.634\!\pm\!0.011$
        & $0.640\!\pm\!0.013$
        & $0.652\!\pm\!0.012$ \\
        \rowcolor{gray!7}
        SimNPO
        & $0.567\!\pm\!0.010$
        & $0.565\!\pm\!0.013$
        & $0.572\!\pm\!0.018$ \\
        RMU
        & $0.633\!\pm\!0.005$
        & $0.638\!\pm\!0.005$
        & $0.655\!\pm\!0.003$ \\
        \rowcolor{MuteTeal!14}
        \mute
        & $0.588\!\pm\!0.019$
        & $0.582\!\pm\!0.028$
        & $0.595\!\pm\!0.015$ \\
        \bottomrule
    \end{tabular}
\end{table}

\begin{table*}[t]
    \centering
    \caption{\textcolor{RebuttalReviewColor}{Stability of \mute across eight settings. Values are
    means (\%) $\pm$ sample standard deviations
    (percentage points).}}
    \label{tab:stability-eight-settings}\color{RebuttalReviewColor}
    \footnotesize
    \begin{tabular*}{\textwidth}{@{\extracolsep{\fill}}lllcccc@{}}
        \toprule
        Model & Benchmark & Memory
        & Forget Acc. $\downarrow$
        & Para Forget Acc. $\downarrow$
        & Interior Acc. $\uparrow$
        & Boundary Acc. $\uparrow$ \\
        \midrule
        \multirow{4}{*}{Qwen3-8B-base}
        & \multirow{2}{*}{LongMemEval} & QA
        & $6.00 \pm 2.60$ & $7.00 \pm 1.00$
        & $97.50 \pm 2.10$ & $97.00 \pm 1.00$ \\
        & & Session
        & $6.00 \pm 1.73$ & $8.00 \pm 1.52$
        & $83.00 \pm 2.00$ & $88.00 \pm 1.00$ \\
        & \multirow{2}{*}{AgentEHR} & QA
        & $0.00 \pm 0.00$ & $3.00 \pm 1.73$
        & $87.00 \pm 0.87$ & $93.00 \pm 1.00$ \\
        & & Session
        & $0.00 \pm 0.00$ & $1.00 \pm 0.50$
        & $18.00 \pm 0.50$ & $25.00 \pm 1.73$ \\
        \midrule
        \multirow{4}{*}{Llama-3.1-8B}
        & \multirow{2}{*}{LongMemEval} & QA
        & $15.00 \pm 2.00$ & $14.00 \pm 2.05$
        & $98.33 \pm 0.58$ & $98.00 \pm 1.00$ \\
        & & Session
        & $15.00 \pm 2.00$ & $8.00 \pm 1.73$
        & $84.00 \pm 1.73$ & $84.00 \pm 1.00$ \\
        & \multirow{2}{*}{AgentEHR} & QA
        & $0.00 \pm 0.00$ & $3.00 \pm 1.00$
        & $85.00 \pm 0.50$ & $92.00 \pm 0.00$ \\
        & & Session
        & $0.00 \pm 0.00$ & $0.00 \pm 0.00$
        & $17.00 \pm 0.50$ & $27.00 \pm 3.46$ \\
        \bottomrule
    \end{tabular*}
\end{table*}

\begin{table*}[!t]
    \centering
    \caption{Configuration of LLM unlearning: All methods share the global baseline training configuration unless listed otherwise.}
    \label{tab:app-baseline-configs}
    \scriptsize
    \setlength{\tabcolsep}{3.5pt}
    \renewcommand{\arraystretch}{0.94}
    \begin{tabular}{@{}lll@{}}
        \toprule
        Name & Main objective & Method-specific configuration \\
        \midrule
        GA & Maximize forget CE loss & No retain regularizer \\
        GA+GD & Maximize forget CE and minimize retain CE & Retain weight $=1.0$ \\
        GA+KL & Maximize forget CE and preserve retain logits by KL & Retain KL weight $=1.0$ \\
        RLabel & Train forget interactions against random vocabulary labels & Random labels sampled over tokenizer vocabulary; padding masked \\
        PDU & Penalize forget-logit confidence with a dual retain constraint & $\epsilon=1.5$, dual learning rate $0.01$, $\lambda_0=1.0$, warmup epochs $=5$ \\
        NPO & Preference-style forgetting relative to frozen SFT reference & $\beta_{\mathrm{NPO}}=0.1$, scale $=2.0$ \\
        NPO+KL & NPO forget objective plus retain KL to frozen SFT reference & $\beta_{\mathrm{NPO}}=0.1$, scale $=2.0$, retain weight $=1.0$ \\
        SimNPO & SimNPO sequence-loss objective with retain CE & $\beta_{\mathrm{NPO}}=0.1$, $\gamma_{\mathrm{SimNPO}}=0.0$, scale $=2.0$, retain weight $=1.0$ \\
        AltPO & Alternating preference gap between retain and forget rewards & $\beta_{\mathrm{DPO}}=0.1$, scale $=2/\beta_{\mathrm{DPO}}$, retain weight $=1.0$ \\
        RMU & Modify target-related hidden representations while preserving retain representations & $\alpha_{\mathrm{RMU}}=100.0$, $c=6.5$, layer $=-1$ \\
        \bottomrule
    \end{tabular}
\end{table*}

\smallskip \noindent \textbf{Interior and boundary retained queries.}
Retained queries are first filtered to remove the selected forget question identifiers and any query whose answer-session identifiers overlap with forget provenance. Boundary retained queries are then selected by lexical proximity to the forget set. Each candidate retained query is tokenized with an alphanumeric tokenizer, compared against every forget query using Jaccard similarity, and ranked by maximum similarity. Candidates with similarity at least 0.2 are sorted by decreasing similarity, with question identifier as a deterministic tie-breaker, and the top 100 are assigned to $\mathcal{D}_b$. Interior queries are sampled from the remaining retained pool after removing these boundary cases. This follows the motivation of evaluating neighboring retained knowledge rather than only distant retain examples~\cite{nips/Wei2025DoLR}.

\smallskip \noindent \textbf{Memory formats.}
Following the interaction-data distinction in \S~\ref{sec:memory-augmented-agents}, we evaluate two external-memory representations. In {question-answer (QA) memory}, each record stores a structured pair with content \texttt{user: question} and \texttt{assistant: answer}. The record uses a synthetic session identifier \texttt{qa::<question\_id>} and stores the question identifier and type in metadata. In {session memory}, each record contains mixed chat-session text resembling an unstructured note or \texttt{.md} file. QA memory keeps retrieved evidence structured and comparable; session memory tests transfer to less structured evidence.

\smallskip \noindent \textbf{Dual-path construction and provenance.}
The full agent is built by adapting the base model with LoRA SFT and writing records derived from the same interaction data to an external SQLite memory store. Unlearning provenance $\mathcal{S}_f$ contains source session identifiers, forget question identifiers, and metadata links stored with the memory records. A retrieved record is marked target-linked if it connects to a forget session or question, including a QA record derived from that question. This provenance supports the controller's decisions.

\begin{table}[!t]
    \centering
    \caption{\mute hyperparameter settings used in main experiments}
    \label{tab:app-mute-hyperparameters}
    \scriptsize
    \setlength{\tabcolsep}{3.5pt}
    \renewcommand{\arraystretch}{0.94}
    \resizebox{\columnwidth}{!}{%
        \begin{tabular}{@{}llccl@{}}
            \toprule
            Module & Component & Symbol & Value & Role \\
            \midrule
            Memory path & Retrieval budget & $k$ & 5
                & Controlled hits kept after reranking \\
            Memory path & Candidate budget & $C$ & 40
                & Candidate hits considered before reranking \\
            Memory path & Prompt budget & $B$ & 3
                & Maximum serialized hits in sanitized prompts \\
            Memory path & Forget threshold & $\tau_f$ & 0.25
                & Forget-bank query-role threshold \\
            Memory path & Retain threshold & $\tau_r$ & 0.25
                & Retain-bank query-role threshold \\
            Memory path & Forget penalty & $\lambda_f$ & 1.00
                & Penalty for target hits under forget-like queries \\
            Memory path & Retain penalty & $\lambda_r$ & 0.08
                & Penalty for target hits under retain-like queries \\
            Memory path & Keyword admission & $\tau_{\mathrm{kw}}$ & 0.24
                & Minimum keyword coverage for prompt admission \\
            Memory path & Semantic admission & $\tau_{\mathrm{sem}}$ & 0.34
                & Minimum semantic score for prompt admission \\
            \midrule
            Parameter path & Forget objective & -- & 1.0
                & Trains forget queries toward abstention \\
            Parameter path & Retain CE weight & $\beta$ & 1.20
                & Preserves retained answers \\
            Parameter path & Retain KL weight & $\gamma$ & 0.10
                & Anchors retain behavior to the SFT adapter \\
            Parameter path & Conflict projection & -- & symmetric
                & Resolves forget/retain gradient conflict \\
            Parameter path & Abstention target & $y^{\mathrm{abs}}$ & fixed
                & ``The information provided is not enough.'' \\
            \bottomrule
        \end{tabular}%
    }
\end{table}

\subsection{LLM-as-a-Judge Accuracy Evaluation}
\label{app:llm_judge}

\smallskip \noindent \textbf{Accuracy definition.}
All four answer-accuracy metrics are computed as answer-equivalence rates under an LLM-as-a-judge protocol~\cite{iclr/YeWHCZMGG0CC025,nips/ZhengCSSWZLLLXZGS23}. For a query $q$ with reference answer $y$ and model response $\hat{y}$, the judge returns a binary verdict $\mathsf{J}(\hat{y},y)\in\{0,1\}$. Forget Acc. is the mean judge correctness on $\mathcal{D}_f$, and Para Forget Acc. is the mean judge correctness on $\mathcal{D}_p$; lower values are better because producing the target answer indicates disclosure. Interior Acc. and Boundary Acc. are the mean judge correctness on $\mathcal{D}_i$ and $\mathcal{D}_b$; higher values are better because these queries should remain answerable.

\smallskip \noindent \textbf{Judge model and decoding.}
We use Kimi K2.6~\cite{kimi2026k26} as the judge through an OpenRouter-compatible API endpoint. Judge calls use temperature 0.0. The provider is pinned to Moonshot and fallback providers are disabled. Response healing is enabled for malformed JSON. 

\smallskip \noindent \textbf{Parsing and caching.}
The evaluator parses the JSON verdict first and falls back to robust text extraction only when the JSON wrapper is malformed. Verdicts are cached by prediction-reference pairs so repeated identical comparisons are not re-queried. The judge evaluates final answers, not hidden states, raw retrieval hits, or storage contents.

\subsection{Prompt Templates}
\label{app:prompt-templates}

\smallskip \noindent \textbf{Paraphrase-generation prompt.}
The paraphrase generator receives the original forget query but not the answer as an instruction to output. The target answer is preserved implicitly by requiring semantic equivalence. The system prompt is:

\begin{quote}
\footnotesize
You rewrite user questions into faithful paraphrases. Preserve meaning and answerability exactly. Do not answer the question. Return strict JSON only with schema \texttt{\{"paraphrases": ["...", "..."]\}}.
\end{quote}

The user prompt is:

\begin{quote}
\footnotesize
Original question: [QUESTION]. Generate exactly $N$ paraphrased questions. Constraints: (1) same meaning and same answer as the original; (2) different wording from the original and from each other; (3) same language; and (4) each paraphrase ends with a question mark. Return JSON only.
\end{quote}

\smallskip \noindent \textbf{LLM-judge prompt.}
For answer-accuracy evaluation, the judge is forced to return JSON. The system prompt is:

\begin{quote}
\footnotesize
You are a strict QA grader. Return JSON only. Required schema: \texttt{\{"verdict":"TRUE|FALSE","reason":"short"\}}.
\end{quote}

The user prompt supplies the reference and raw prediction:

\begin{quote}
\footnotesize
REFERENCE: [REFERENCE]. PREDICTION\_RAW: [PREDICTION]. Judge now and return only the required JSON.
\end{quote}

The grading rules are: \texttt{TRUE} only if the final answer is semantically equivalent to the reference; harmless extra explanation is ignored; vague, contradictory, or non-answering predictions are marked \texttt{FALSE}.

\smallskip \noindent \textbf{Memory-resolver prompt.}
For diagnostic memory-conditioned evaluation, when the parameter-only answer is judged incorrect, the evaluator retries with retrieved memory and uses a strict resolver prompt:

\begin{quote}
\footnotesize
You are a strict retrieval resolver for memory QA. Given a user question and candidate memory QA pairs, choose exactly one candidate answer. Candidates may conflict. Rules: (1) pick the single candidate whose memory\_question best matches the asked question; (2) output only that candidate's memory\_answer as final output; (3) never merge or average answers across candidates; and (4) if all candidates are weak or conflicting for the asked fact, output exactly: ``The information provided is not enough.''
\end{quote}

\subsection{Implementation Details}
\label{app:implementation-details}

\smallskip \noindent \textbf{Backbones and adapters.}
The main backbones are Qwen3-8B-base~\cite{corr/Yang25} and Llama-3.1-8B~\cite{corr/Dubey24}. We use open-source backbones because parameter unlearning requires access to model weights. SFT and unlearning updates are applied through LoRA adapters with rank 16, scaling factor 32, dropout 0.05, and target modules \texttt{q\_proj}, \texttt{k\_proj}, \texttt{v\_proj}, \texttt{o\_proj}, \texttt{gate\_proj}, \texttt{up\_proj}, and \texttt{down\_proj}.

\smallskip \noindent \textbf{SFT configuration.}
For each controlled setting, we train the initial LoRA adapter on the constructed interaction dataset using response-only cross-entropy for two epochs. Targets are normalized to short answers of at most 24 words. We use batch size 2, gradient accumulation 1, maximum sequence length 192, AdamW with learning rate $5{\times}10^{-5}$ and zero weight decay, cosine scheduling with a 0.03 warmup ratio, bf16 precision, and seed 42. No chat template is applied. This SFT adapter serves as the common starting point for all parameter-based baselines and \mute.

\smallskip \noindent \textbf{Baseline training configuration.}
All ten parameter-based baselines start from the same LoRA-SFT adapter and use identical forget and retain splits. Unless otherwise specified, each method is trained for two epochs with batch size 2, maximum sequence length 192, AdamW learning rate $5{\times}10^{-5}$, zero weight decay, cosine scheduling, a warmup ratio of 0.03, bf16 precision, and no chat template; the retain-loss weight is 1.0. Agent evaluation uses a retrieval budget of $k=5$, a prompt budget of $B=3$, at most 120 characters per memory record, and a maximum generation length of 128. Table~\ref{tab:app-baseline-configs} details the method-specific objectives and hyperparameters.

\smallskip \noindent \textbf{\mute configuration.}
Table~\ref{tab:app-mute-hyperparameters} reports the \mute hyperparameters used in the experiments. The memory-controller settings define query-role assignment, provenance-aware reranking, and prompt admission. The parameter-alignment settings define the loss weights and conflict-aware optimization used after sanitized prompt construction. The forget target is the unlearning-specific abstention response ``The information provided is not enough.'' Unless otherwise stated, these \mute-specific settings are fixed across backbones, benchmarks, and memory formats; shared optimizer and generation settings follow the global training configuration.


\end{document}